\documentclass[aps,prd,twocolumn,superscriptaddress,nofootinbib,floatfix]{revtex4-2}

\usepackage{amsmath,amssymb}
\usepackage{slashed}
\usepackage{graphicx}
\usepackage{xcolor}
\usepackage[colorlinks=true,linkcolor=blue,citecolor=blue,urlcolor=blue]{hyperref}

\newcommand{\cmg}{{\rm cm^2/g}}
\newcommand{\kms}{{\rm km/s}}
\newcommand{\mchi}{m_\chi}
\newcommand{\mphi}{m_\phi}

\begin{document}

\title{How heavy can thermal self-interacting dark matter be?}

\author{Manoranjan Dutta}
\email{md@nlu.ac.in}
\affiliation{Department of Physics, North Lakhimpur University, Khelmati,
North Lakhimpur 787031, Assam, India}


\begin{abstract}
Self-interacting dark matter with a light mediator produces a cross section
that falls with velocity, as suggested by the inner structure of halos from
dwarf galaxies to galaxy clusters. If the dark matter is a thermal relic that
annihilates into the mediator, the coupling is not free but fixed by the
relic abundance as a function of the dark matter mass. We show that this
implies an upper limit on the dark matter mass that follows from the shape of
the velocity dependence alone. We compute the self-scattering cross sections
from converged partial waves, including the spin statistics of identical and
distinguishable fermions for both attractive and repulsive potentials, and fit
them to the cross sections inferred from dwarf galaxies to galaxy clusters.
For Majorana dark matter with a scalar mediator we find $\mchi<34$~GeV at
$95\%$ confidence level, and for Dirac dark matter with a scalar mediator
$\mchi<66$~GeV. The limit is set by the cluster data and disappears without
them. For Dirac dark matter with a vector mediator, whose $s$-wave annihilation
requires a coupling about five times smaller, no mass reproduces the data with
a mediator heavy enough to satisfy the $N_{\rm eff}$ bound. Including galaxy groups, whose cross sections are inferred from lensing and
stellar kinematics, tightens the $99.7\%$ CL limits from $50$ and $81$~GeV
to $41$ and $69$~GeV. A systematic floor on the scatter of the inferred
cross sections, in contrast, relaxes the $95\%$ CL limits to $57$ and $88$~GeV. The limits apply to any model in which a fermion freezes out by
annihilation into the light mediator that also mediates its
self-interaction.
\end{abstract}

\maketitle

\section{Introduction}
\label{sec:intro}

Collisionless cold dark matter (DM) describes the large-scale structure of
the Universe with great success, while the inner regions of galaxies and
clusters have long been a testing ground for its small-scale
predictions~\cite{Bullock:2017xww}. Self-interacting dark matter
(SIDM)~\cite{Carlson:1992fn,Spergel:1999mh,Tulin:2017ara,Adhikari:2022sbh,Dutta:2024ydz}
transfers heat into the inner halo, lowers the central
density~\cite{Vogelsberger:2012ku,Rocha:2012jg,Peter:2012jh}, and links the
inner structure of a halo to its assembly
history~\cite{Oman:2015xda,Kamada:2016euw}. The cross sections inferred from systems with different
characteristic velocities are not the same: values of order $1~\cmg$ are
preferred in dwarf and low-surface-brightness galaxies, whereas galaxy
clusters require about $0.1~\cmg$~\cite{Kaplinghat:2015aga}. A cross section
that decreases with velocity arises naturally when the interaction is
mediated by a particle much lighter than the DM, through a Yukawa potential
whose range is set by the mediator
mass~\cite{Feng:2009hw,Buckley:2009in,Loeb:2010gj,Tulin:2012wi,Tulin:2013teo}.

The light mediator has a second role. If the DM was in thermal equilibrium
in the early Universe, its abundance today is set by annihilation into pairs
of mediators, with a rate controlled by the same coupling that governs
self-scattering. The coupling is then a function of the DM mass rather than
a free parameter, and the self-scattering cross section depends only on the
two masses. This removes much of the freedom usually exploited in SIDM fits,
and it raises a simple question: \emph{how heavy can thermal SIDM be?}

Three ingredients are needed to answer it, and to our knowledge they have not
been combined. First, the cross sections must be computed beyond the Born
approximation: for the couplings and masses of interest, scattering is
resonant at dwarf-galaxy velocities and semi-classical at cluster
velocities, and analytic interpolations between these regimes can be off
by tens of percent or more~\cite{Tulin:2013teo,Colquhoun:2020adl}.
Second, the coupling must be fixed by the relic abundance, including the
thermal history of the dark sector~\cite{Feng:2008mu}. Third, the result
must be confronted with the data through a likelihood rather than a target
band. The fit of Ref.~\cite{Kaplinghat:2015aga} used partial waves but set
the coupling equal to the fine-structure constant; Ref.~\cite{Colquhoun:2020adl}
derived analytic semi-classical cross sections for distinguishable and
identical particles, checked against exact partial-wave results, without a
fit to data; Ref.~\cite{Bringmann:2016din} fixed the coupling by the relic
abundance but used approximate cross sections and a target range of $\sigma/m$.
Reference~\cite{Jia:2020epjc} fixed the coupling by the relic abundance for a scalar
mediator and found SIDM masses of about $10$-$40$~GeV, using analytic
approximations for the cross sections and target ranges for the data, and
Ref.~\cite{RomeroJorge:2026dmz} combined semi-classical cross sections with
acceptance bands, for dark matter whose relic abundance is set by annihilation
into SM fermions through a kinetically mixed dark photon. The fits of Refs.~\cite{Girmohanta:2022dog,Chu:2018fzy} rely on the Born
approximation or on a resonance parametrization.

In a recent study of a model in which the SIDM mediator also breaks lepton
number~\cite{Dutta:2026alj}, we found that the relic-constrained fit bounds
the mass of the pseudo-Dirac dark matter from above, $\mchi\lesssim70$~GeV at
$95\%$ confidence level (CL) for the two-dimensional region. Here we show that such a limit is a general property of
thermal SIDM with a light mediator, explain its physical origin, and compute it
for the minimal set of fermionic cases: Majorana and Dirac DM with a scalar
mediator, and Dirac DM with a vector mediator, where the potential between
particle and antiparticle is attractive and that between identical particles is
repulsive. We fit two sets of inferred cross
sections~\cite{Kaplinghat:2015aga,Sagunski:2020spe}, which share their cluster
data but analyze it differently, both separately and in combinations that use each
system once. We also compare the preferred mediator masses with cosmological and
direct-detection constraints.

We find that the cluster data bound the DM mass from above: $\mchi<34$~GeV
for Majorana and $\mchi<66$~GeV for Dirac DM with a scalar mediator at $95\%$
CL, while Dirac DM with a vector mediator reproduces the data only with a
mediator lighter than the $N_{\rm eff}$ bound allows. The limits change moderately with
the thermal history and with the inclusion of galaxy groups, and a systematic
floor for the scatter of the inferred cross sections relaxes them to $57$ and
$88$~GeV respectively.

The paper is organized as follows. In Sec.~\ref{sec:models} we define the models, and in Sec.~\ref{sec:relic} we fix
the couplings by requiring the correct relic abundance.
Section~\ref{sec:xsec} describes the computation of the self-scattering cross sections.
Section~\ref{sec:data} describes the data and the statistical methods used in the analysis. The physical origin
of the mass limit is discussed in Sec.~\ref{sec:origin}, and the results are
presented in Sec.~\ref{sec:results}. Section~\ref{sec:cosmo} discusses the
constraints on the mediator from cosmology and direct detection. Section~\ref{sec:discussion} summarizes the results, implications and limitations. The numerical method is briefly
described in Appendix~\ref{app:numerics}.

\section{Models}
\label{sec:models}

We consider a fermion $\chi$ of mass $\mchi$ coupled to a mediator $\phi$ of
mass $\mphi\ll\mchi$, through one of the interactions
\begin{align}
\text{A:}\quad &\mathcal L\supset-\frac{y}{2}\,\phi\,\overline{\chi}\chi,
&&\chi\ \text{Majorana},\ \phi\ \text{scalar}, \label{eq:LA}\\
\text{B:}\quad &\mathcal L\supset-y\,\phi\,\overline{\chi}\chi,
&&\chi\ \text{Dirac},\ \phi\ \text{scalar}, \label{eq:LB}\\
\text{C:}\quad &\mathcal L\supset g\,\phi_\mu\,\overline{\chi}\gamma^\mu\chi,
&&\chi\ \text{Dirac},\ \phi_\mu\ \text{vector}. \label{eq:LC}
\end{align}
In the non-relativistic limit, the exchange of $\phi$ between two DM
particles produces the Yukawa potential
\begin{equation}
V(r)=\mp\,\alpha\,\frac{e^{-\mphi r}}{r},\qquad
\alpha=\frac{y^2}{4\pi}\ \text{or}\ \frac{g^2}{4\pi},
\label{eq:yukawa}
\end{equation}
which is attractive ($-$) for scalar exchange between any pair of
particles~\cite{Kahlhoefer:2017umn} and for vector exchange between particle and antiparticle, and
repulsive ($+$) for vector exchange between identical particles. In
cases B and C we assume the DM to be symmetric, with equal numbers of particles and
antiparticles. Spin-dependent corrections to Eq.~\eqref{eq:yukawa} are
suppressed by powers of the momentum transfer over $\mchi$ and are
neglected.

The cases differ in two ways that matter for self-scattering: the sign of the
potential and the symmetry of the two-body states. Two identical fermions are
in antisymmetric states, so that even partial waves occur only in the spin
singlet and odd partial waves only in the spin triplet, whereas a
particle-antiparticle pair is distinguishable and all partial waves occur in
both spin states. The combinations relevant for halos are summarized in
Table~\ref{tab:cases}.

An axial-vector mediator coupled to Majorana DM produces, in addition to a
spin-spin Yukawa term, a tensor potential that couples partial waves with
$\Delta\ell=2$ and is singular at short
distances~\cite{Bellazzini:2013foa,Tulin:2017ara}. Its treatment requires
coupled-channel scattering, and we leave it to future work.

\begin{table}[t]
\begin{ruledtabular}
\begin{tabular}{cccl}
Case & DM & Mediator & Scattering pairs \\
\hline
A & Majorana & scalar & $\chi\chi$: $1$, attractive, id \\
B & Dirac & scalar & $\chi\bar\chi$: $\tfrac12$, attractive, dist; \\
  &       &        & $\chi\chi,\bar\chi\bar\chi$: $\tfrac12$, attractive, id \\
C & Dirac & vector & $\chi\bar\chi$: $\tfrac12$, attractive, dist; \\
  &       &        & $\chi\chi,\bar\chi\bar\chi$: $\tfrac12$, repulsive, id \\
\end{tabular}
\end{ruledtabular}
\caption{Model cases. Last column: scattering pairs, their weights in
Eq.~\eqref{eq:sigma_eff}, sign of the potential, and spin statistics (id:
identical; dist: distinguishable).}
\label{tab:cases}
\end{table}

Case A corresponds to the self-scattering of the lighter state in the
pseudo-Dirac model of Ref.~\cite{Dutta:2026alj}, where the mass splitting is
large enough that inelastic scattering, which can otherwise
dominate~\cite{Dutta:2021wbn}, is closed in halos. Here we treat the
cases as simplified models and do not assume any particular ultraviolet
completion (for realizations with light mediators see, e.g.,
Refs.~\cite{Borah:2021pet,Borah:2021rbx,Dutta:2022knf,Dutta:2025xlv}): the only assumptions are that the DM is a thermal relic, that it
annihilates dominantly into pairs of mediators, and that the same coupling
controls self-scattering.

\section{Relic abundance}
\label{sec:relic}

\subsection{Annihilation cross sections}

For $\mphi\ll\mchi$ the dominant annihilation channel is $\chi\chi\to\phi\phi$
(case A) or $\chi\bar\chi\to\phi\phi$ (cases B and C), through $t$- and
$u$-channel exchange of $\chi$. At center-of-mass energy $\sqrt s$, we compute
\begin{equation}
\sigma(s)=\frac12\,\frac{1}{64\pi^2s}\,\frac{|\mathbf k|}{|\mathbf p|}
\int d\Omega\;\overline{|\mathcal M|^2},
\label{eq:sigma_s}
\end{equation}
with $|\mathbf p|=(s/4-\mchi^2)^{1/2}$ and $|\mathbf k|=(s/4-\mphi^2)^{1/2}$,
the factor $1/2$ for the identical mediators in the final state, and the bar
denoting the average over the four initial spin states and the sum over final
polarizations. Both Lagrangians~\eqref{eq:LA} and \eqref{eq:LB} give the
vertex $-iy$, so that for cases A and B,
\begin{equation}
\begin{gathered}
\mathcal M=y^2\,\bar v(p_2)\,\Gamma\,u(p_1),\\
\Gamma=\frac{\slashed p_1-\slashed k_1+\mchi}{t-\mchi^2}
+\frac{\slashed p_1-\slashed k_2+\mchi}{u-\mchi^2},
\end{gathered}
\label{eq:M_scalar}
\end{equation}
and for case C,
\begin{equation}
\begin{gathered}
\mathcal M=g^2\,\epsilon^*_\mu(k_1)\,\epsilon^*_\nu(k_2)\,\bar v(p_2)\,\Gamma^{\mu\nu}u(p_1),\\
\Gamma^{\mu\nu}=\frac{\gamma^\nu(\slashed p_1-\slashed k_1+\mchi)\gamma^\mu}{t-\mchi^2}
+\frac{\gamma^\mu(\slashed p_1-\slashed k_2+\mchi)\gamma^\nu}{u-\mchi^2},
\end{gathered}
\label{eq:M_vector}
\end{equation}
with $t=(p_1-k_1)^2$ and $u=(p_1-k_2)^2$. In case C, we sum the polarizations
with $-g_{\mu\nu}$, since the terms proportional to $k_\mu k_\nu/\mphi^2$ cancel
between the two diagrams for a conserved current. We evaluate the traces in
$\overline{|\mathcal M|^2}$ numerically with explicit Dirac matrices and
integrate over the scattering angle. In the non-relativistic limit,
\begin{align}
\text{A, B:}\quad & \sigma v_{\rm rel}\simeq\frac{3\pi\alpha^2}{8\mchi^2}\,v_{\rm rel}^2,
\label{eq:sv_scalar}\\
\text{C:}\quad & \sigma v_{\rm rel}\simeq\frac{\pi\alpha^2}{\mchi^2},
\label{eq:sv_vector}
\end{align}
where $v_{\rm rel}=4|\mathbf p|/\sqrt s$ is the relative velocity; our
numerical cross sections reproduce both limits to better than $0.1\%$.
Annihilation into two scalars is $p$-wave. Two identical scalars must be in a
state of even orbital angular momentum, which has $CP=+1$ and $J=L$ even. Of
the two $s$-wave fermion states, the spin singlet has $CP=-1$, and the spin
triplet has $J=1$, so neither can annihilate into scalars. Annihilation into
two vectors has no such restriction and proceeds in the $s$-wave. Since
$\langle v_{\rm rel}^2\rangle=6/x\simeq0.3$ at freeze-out, the same relic
abundance requires a coupling about five times larger in the $p$-wave cases
than in the $s$-wave case. We use Eq.~\eqref{eq:sigma_s} in the Boltzmann
equation; the non-relativistic limits serve as checks and fix the scaling used
in Sec.~\ref{sec:origin}.

We multiply Eq.~\eqref{eq:sigma_s} by the Coulomb Sommerfeld factor of the
annihilating partial wave~\cite{Hisano:2003ec,ArkaniHamed:2008qn,Iengo:2009ni,Cassel:2009wt},
\begin{equation}
S_0=\frac{2\pi\eta}{1-e^{-2\pi\eta}},\qquad S_1=S_0\,(1+\eta^2),\qquad
\eta=\frac{\alpha}{v_{\rm rel}},
\label{eq:sommerfeld}
\end{equation}
with $S_1$ for the $p$-wave cases A and B and $S_0$ for case C. At freeze-out
$\eta\lesssim10^{-1}$, and the factor lowers the relic coupling by at most
$7\%$ (case B at $\mchi=100$~GeV) and by about $3\%$ in cases A and C.
Bound-state formation is negligible at freeze-out for these couplings, since
its rate is suppressed by $(\alpha/v_{\rm rel})^4$~\cite{vonHarling:2014kha}.

\subsection{Boltzmann equation and thermal history}

\begin{figure}[!htb]
\centering
\includegraphics[width=\columnwidth]{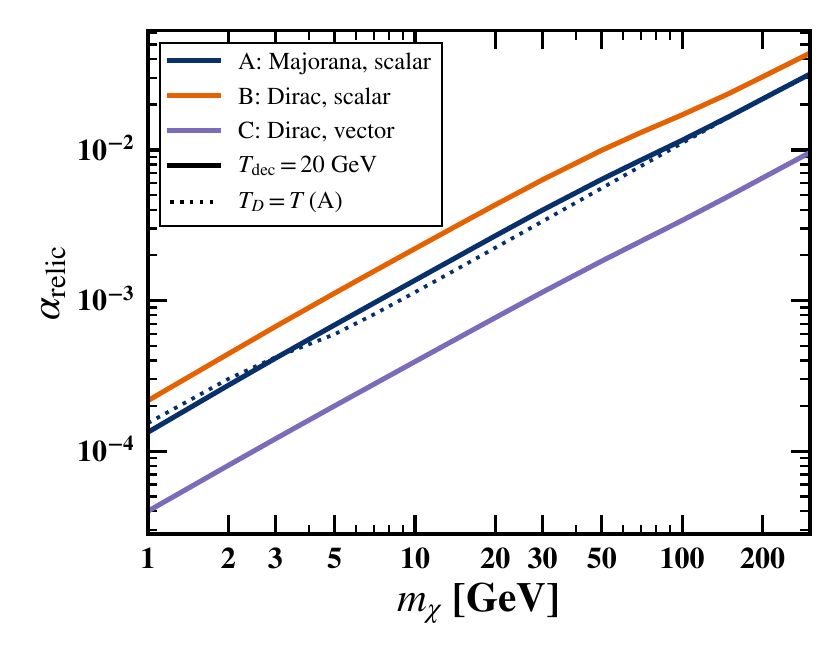}
\caption{Relic coupling as a function of the DM mass.}
\label{fig:alpha_relic}
\end{figure}

For case A, we follow the comoving abundance $Y=n_\chi/s$, with $s$ the
entropy density, and for cases B and C, the total abundance
$Y=(n_\chi+n_{\bar\chi})/s$ of the symmetric population, for which the
annihilation rate per particle is reduced by a factor of
two~\cite{Griest:1990kh}. With the thermal average of
Ref.~\cite{Gondolo:1990dk}, we solve
\begin{equation}
\frac{dY}{dx}=-\frac{s\,\langle\sigma v_{\rm rel}\rangle_{\rm eff}}{x\,H}
\left(1+\frac13\frac{d\ln g_{*s}}{d\ln T}\right)\big(Y^2-Y_{\rm eq}^2\big),
\label{eq:boltzmann}
\end{equation}
with $x=\mchi/T$, $\langle\sigma v_{\rm rel}\rangle_{\rm eff}=\langle\sigma v_{\rm rel}\rangle$
for case A and $\langle\sigma v_{\rm rel}\rangle/2$ for cases B and C, and with
the effective numbers of degrees of freedom $g_*$ and $g_{*s}$ of the SM from
lattice determinations across the QCD crossover~\cite{Saikawa:2018rcs}. The
thermal average is taken at the temperature $T_D$ of the dark sector,
\begin{equation}
\begin{split}
\langle\sigma v_{\rm rel}\rangle={}&\frac{1}{8\mchi^4T_DK_2^2(\mchi/T_D)}\\
&\times\int_{4\mchi^2}^\infty ds\;\sigma(s)\,(s-4\mchi^2)\sqrt s\,K_1\!\left(\frac{\sqrt s}{T_D}\right),
\end{split}
\label{eq:sigmav_thermal}
\end{equation}
with $\sigma(s)$ including the Sommerfeld factor, and
\begin{equation}
Y_{\rm eq}=\frac{g_\chi}{2\pi^2}\,\frac{\mchi^2T_D}{s}\,K_2\!\left(\frac{\mchi}{T_D}\right),
\label{eq:Yeq}
\end{equation}
with $g_\chi=2$ for case A and $g_\chi=4$ for the $\chi$ and $\bar\chi$ of cases
B and C. The entropy density and the Hubble rate include the dark sector,
\begin{align}
s&=\frac{2\pi^2}{45}\left(g_{*s}T^3+g_{*s}^DT_D^3\right),\\
H^2&=\frac{8\pi}{3M_{\rm Pl}^2}\,\frac{\pi^2}{30}\left(g_*T^4+g_*^DT_D^4\right),
\end{align}
where $g_*^D$ and $g_{*s}^D$ count $\chi$ (and $\bar\chi$) and the mediator,
with one scalar or three vector polarizations, and are computed with their
masses. The relic abundance is
$\Omega_\chi h^2=2.744\times10^8\,(\mchi/{\rm GeV})\,Y_\infty$, and the coupling
$\alpha^{\rm relic}(\mchi)$, shown in Fig.~\ref{fig:alpha_relic}, is the value
for which $\Omega_\chi h^2=0.120$~\cite{Planck:2018vyg}.

We take the dark sector to decouple from the Standard Model (SM) at a
temperature $T_{\rm dec}$ above freeze-out and thereafter to evolve with its
own temperature $T_D$, fixed by separate entropy
conservation in the two sectors~\cite{Feng:2008mu,Bernal:2015ova},
\begin{equation}
\frac{g_{*s}^D(T_D)\,T_D^3}{g_{*s}(T)\,T^3}
=\frac{g_{*s}^D(T_{\rm dec})}{g_{*s}(T_{\rm dec})}\qquad(T<T_{\rm dec}).
\label{eq:TD}
\end{equation}
As the DM becomes
non-relativistic, its entropy heats the mediators, so that $T_D>T$ at
freeze-out and a larger coupling is required. We take $T_{\rm dec}=20$~GeV
as the default. Such a history arises when the couplings of the mediator
to the SM are too weak to maintain equilibrium below $T_{\rm dec}$ but strong
enough for the mediator to decay before Big Bang nucleosynthesis; we discuss
which couplings are allowed in Sec.~\ref{sec:cosmo}. For comparison, we also
show for case A the history in which the dark sector remains in equilibrium with the SM through
freeze-out, so that $T_D=T$ (dotted line in Fig.~\ref{fig:alpha_relic}). Varying $T_{\rm dec}$ between $10$ and $40$~GeV changes
$\alpha^{\rm relic}$ by at most $9\%$ in case A and $13\%$ in case B for
$\mchi=5$-$100$~GeV, less than the difference between the two thermal
histories.

Figure~\ref{fig:alpha_relic} shows the resulting couplings. Over the mass
range of interest the ratio $\alpha^{\rm relic}/\mchi$ varies only slowly,
through $g_*$ and the logarithmic dependence of the freeze-out temperature on
the mass: between $3$ and $100$~GeV, $\alpha^{\rm relic}/\mchi\simeq
(1.2$-$1.4)\times10^{-4}~{\rm GeV^{-1}}$ for case A, $(1.7$-$2.2)\times10^{-4}~{\rm GeV^{-1}}$
for case B and $(3.4$-$4.0)\times10^{-5}~{\rm GeV^{-1}}$ for case C with the
decoupled dark sector. The coupling of case B is about $1.5$ times that of case A, which reflects
the larger number of degrees of freedom of the symmetric Dirac population,
and the factor of about five between B and C reflects the absence of the
$v_{\rm rel}^2$ suppression in $s$-wave annihilation. This near-constancy of $\alpha^{\rm relic}/\mchi$ is the origin of the mass limit derived below.

\section{Self-scattering cross sections}
\label{sec:xsec}

\subsection{Partial waves}

The radial Schr\"odinger equation for the partial wave $\ell$ of a pair with
reduced mass $\mchi/2$ and relative velocity $v_{\rm rel}$ reads, in terms of
$x=\mphi r$,
\begin{equation}
\begin{gathered}
u_\ell''+\Big[\kappa^2-\frac{\ell(\ell+1)}{x^2}\pm b\,\frac{e^{-x}}{x}\Big]u_\ell=0,\\
\kappa=\frac{\mchi v_{\rm rel}}{2\mphi},\qquad b=\frac{\alpha\,\mchi}{\mphi},
\end{gathered}
\label{eq:schroedinger}
\end{equation}
with the upper sign for an attractive and the lower sign for a repulsive
potential. For thermal couplings, $b$ ranges from $\mathcal O(0.1)$ to
several hundred and $\kappa$ from $10^{-3}$ to above $10^2$, so that a single
point in the $(\mchi,\mphi)$ plane can be resonant in dwarf galaxies and
semi-classical in clusters. In the attractive case, zero-energy resonances
occur at $b\simeq1.68,\,6.45,\,14.3,\ldots$~\cite{Tulin:2012wi,Tulin:2013teo}, when a new
$s$-wave bound state appears; no such resonances exist for a repulsive
potential.

\begin{figure}[!htb]
\centering
\includegraphics[width=\columnwidth]{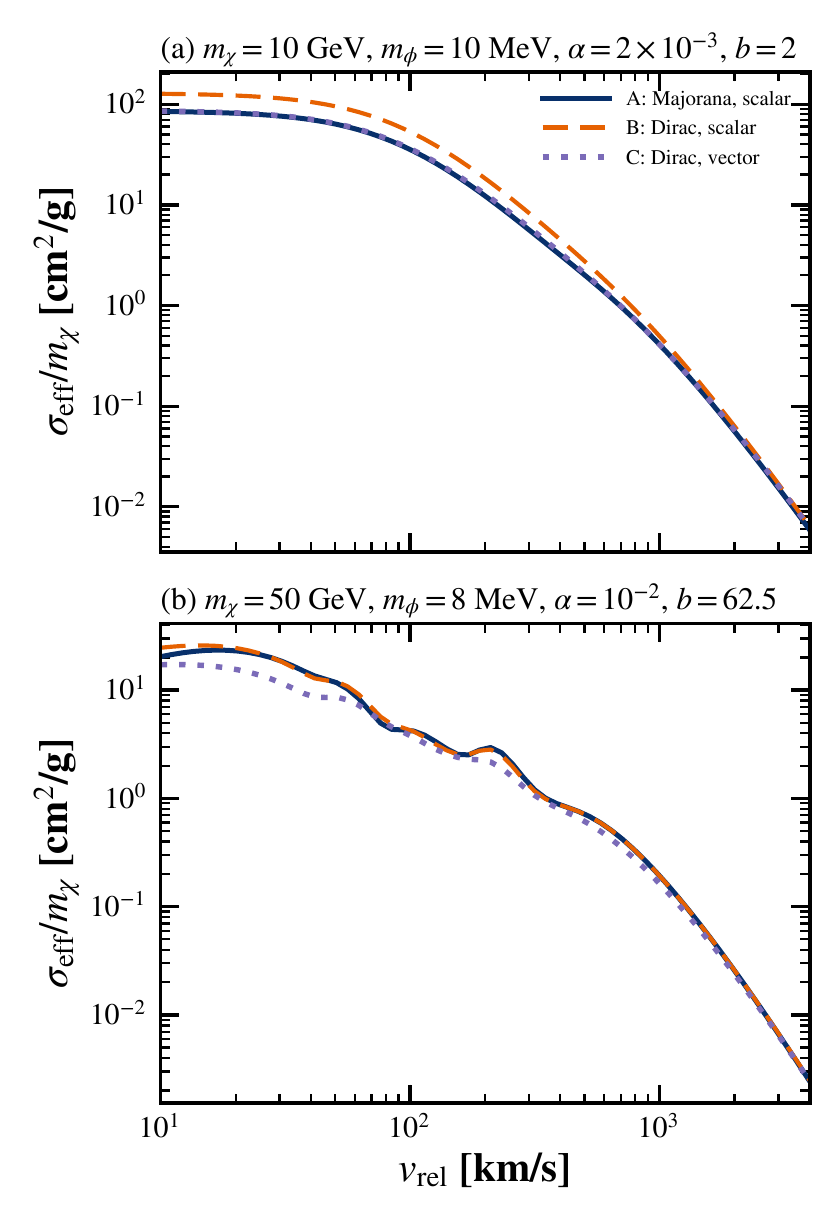}
\caption{Effective cross section of the three cases at (a) $b=2$ and (b)
$b=62.5$.}
\label{fig:sigma_v}
\end{figure}

We obtain the phase shifts $\delta_\ell(\kappa)$ by integrating
Eq.~\eqref{eq:schroedinger} outward from the regular solution and matching to
the free solutions at large $x$, and use the Born phase shifts once these are
small (Appendix~\ref{app:numerics}). We characterize the momentum
transfer by the viscosity cross section~\cite{Tulin:2013teo,Colquhoun:2020adl},
which is defined for both identical and distinguishable particles and is
insensitive to forward and backward scattering. Normalizing it so that it
equals the total cross section for isotropic scattering, we have
\begin{align}
\sigma_V^{\rm dist}&=\frac{6\pi}{k^2}\sum_{\ell}X_\ell,
&\sigma_V^{\rm id}&=\frac{3\pi}{k^2}\sum_{\ell}w_\ell\,X_\ell,
\label{eq:sigmaV_id}
\end{align}
with
\begin{equation}
X_\ell=\frac{(\ell+1)(\ell+2)}{2\ell+3}\sin^2(\delta_{\ell+2}-\delta_\ell),
\end{equation}
$k=\mchi v_{\rm rel}/2$, and spin weights $w_\ell=1$ for even and $w_\ell=3$
for odd $\ell$. With this normalization $\sigma_V$ is larger by a factor
$3/2$ than the viscosity cross section of Ref.~\cite{Colquhoun:2020adl}, for
both identical and distinguishable pairs.
The effective cross section that controls heat transfer in a halo is the
average over the scattering pairs of Table~\ref{tab:cases},
\begin{equation}
\sigma_{\rm eff}=\sum_{p}f_p\,\sigma_V^{(p)},
\label{eq:sigma_eff}
\end{equation}
with $f_p$ the pair weights given there.
Figure~\ref{fig:sigma_v} shows it for the three cases at the same $\mchi$,
$\mphi$ and $\alpha$, in the regimes where few ($b=2$) and many ($b=62.5$)
partial waves contribute, so that the differences between the cases arise
only from spin statistics and the sign of the potential.

At $b=2$, where $s$-wave scattering dominates below $100~\kms$, case A is $2/3$
of case B: identical fermions scatter in the $s$ wave
only in the spin singlet, so that $\sigma_V^{\rm id}=\sigma_V^{\rm dist}/2$,
and case B averages the two. Case C nearly coincides with case A, since its
repulsive channel contributes little and its cross section is close to half
that of the $\chi\bar\chi$ pair. At $b=62.5$ many partial waves contribute,
the effect of spin statistics averages out, and cases A and B agree to within
about $8\%$ above $30~\kms$, whereas case C remains $6$-$36\%$ below case B
up to about $1000~\kms$ because of its repulsive channel. At cluster
velocities the three cases converge.

\subsection{Comparison with approximations}

We compare the exact cross sections with two approximations: the first-order
Born phase shifts, and the analytic expressions of the CLASSICS
code~\cite{Colquhoun:2020adl}, which uses semi-classical formulas for
$\kappa>1$ and the Hulth\'en approximation for $s$-wave scattering at
$\kappa<0.4$~\cite{Tulin:2013teo}. The Born approximation agrees to within
$4\%$ for $b\lesssim0.1$, as in case C, but underestimates the cross
section by a factor of five at the best fit of case B, where $b\simeq1$, and
errs by factors of five to ten in the resonant islands and by more at the
lowest velocities. The CLASSICS expressions agree to within about $15\%$
for $\kappa\gtrsim5$, but deviate by up to $45\%$ for $\kappa\sim2$-$5$,
by up to a factor of three for $\kappa\sim0.5$-$1$, and by factors of two to
more than ten at low velocity in the resonant islands.

These deviations matter for the fit (Table~\ref{tab:approx}). Near the best fits of the exact
calculation, the CLASSICS expressions raise $\chi^2$ by $1.3$ for case A at
$\mchi=5$~GeV, by $5.0$ and $3.9$ in the islands of case A at $20$ and
$45$~GeV, and by $3.4$ in the island of case B at $80$~GeV; the Born
approximation raises it by $5$ to $42$. These shifts are comparable to the
values of $\Delta\chi^2$ that define the limits, so that the limits require
the exact partial waves.

\begin{table}[!htb]
\begin{ruledtabular}
\begin{tabular}{ccccccc}
Case & $\mchi$ [GeV] & $\mphi$ [MeV] & $b$ & $\chi^2_{\rm exact}$ & $\Delta\chi^2_{\rm CLASSICS}$ & $\Delta\chi^2_{\rm Born}$ \\
\hline
A & $5$  & $7.1$  & $0.49$ & $33.0$ & $1.3$ & $4.9$ \\
B & $10$ & $21.5$ & $1.0$  & $33.1$ & $0.2$ & $41.8$ \\
A & $20$ & $10.0$ & $5.4$  & $37.0$ & $5.0$ & $22.2$ \\
A & $30$ & $9.0$  & $13$   & $35.6$ & $3.1$ & $13.9$ \\
A & $45$ & $6.9$  & $38$   & $38.9$ & $3.9$ & $15.5$ \\
B & $40$ & $9.4$  & $35$   & $33.6$ & $0.1$ & $9.5$ \\
B & $60$ & $7.0$  & $99$   & $37.8$ & $0.0$ & $8.0$ \\
B & $80$ & $7.3$  & $158$  & $41.7$ & $3.4$ & $6.4$ \\
\end{tabular}
\end{ruledtabular}
\caption{Increase of $\chi^2$ (KTY data) when the exact cross sections are
replaced by the CLASSICS expressions or the Born approximation, near the best
fits (first two rows) and in the resonant islands.}
\label{tab:approx}
\end{table}

\section{Data and statistical method}
\label{sec:data}

\subsection{Datasets}

We use two sets of self-interaction cross sections inferred from the
structure of halos. They differ in the systems, the halo modeling and the
treatment of systematic uncertainties, and we fit them both separately and
combined.
\begin{enumerate}
\item \emph{Field galaxies and clusters (KTY)}: the values of
Ref.~\cite{Kaplinghat:2015aga}, obtained from the rotation curves of five
dwarf galaxies of the THINGS survey~\cite{Oh:2010ea} and seven
low-surface-brightness galaxies~\cite{KuziodeNaray:2007qi}, and from the
density profiles of six relaxed clusters~\cite{Newman:2012nw,Newman:2012nv}.
They span average velocities from about $30$ to $1800~\kms$.
\item \emph{Groups and clusters}: the cross sections inferred in
Ref.~\cite{Sagunski:2020spe} from a Jeans analysis of the stellar kinematics
of the central galaxies, together with lensing, of eight galaxy groups and
seven clusters: $\sigma/m=0.5\pm0.2~\cmg$ for the groups at
$\langle v\rangle=1150~\kms$ and $0.19\pm0.09~\cmg$ for the clusters
at $\langle v\rangle=1900~\kms$. The clusters are drawn from the same sample
of Refs.~\cite{Newman:2012nw,Newman:2012nv} as those of the KTY set, but are
analyzed with a different halo model, with and without adiabatic contraction.
\end{enumerate}
Since the two sets share the clusters, we combine them only in ways that use
each system once: the KTY set with the groups of Ref.~\cite{Sagunski:2020spe},
and the KTY set without its clusters with the groups and clusters of
Ref.~\cite{Sagunski:2020spe}. The second combination tests the dependence of
the limits on the analysis of the cluster data.
We do not include the Milky Way dwarf spheroidals, whose inferred cross
sections depend strongly on the assumed halo model and tidal
history~\cite{Zavala:2012us,Correa:2020qam,Valli:2017ktb}. Both sets use the same velocity
average, which we apply to the model,
\begin{equation}
\left(\frac{\sigma_{\rm eff}}{\mchi}\right)^{\rm th}
=\frac{\int dv\,v^3e^{-v^2/v_0^2}\,\sigma_{\rm eff}(v)/\mchi}
{\int dv\,v^3e^{-v^2/v_0^2}},
\label{eq:vavg}
\end{equation}
i.e., $\langle\sigma v\rangle/\langle v\rangle$ over a Maxwell--Boltzmann
distribution of relative velocities whose mean is the quoted velocity,
$\langle v\rangle=2v_0/\sqrt\pi$.

\subsection{Likelihood}

For each dataset we define
\begin{equation}
\chi^2=\sum_i\frac{\big[\log_{10}(\sigma_{\rm eff}/\mchi)_i^{\rm th}
-\log_{10}(\sigma/m)_i^{\rm inf}\big]^2}{\Delta_i^2+\Delta_{\rm sys}^2},
\label{eq:chi2}
\end{equation}
where $\Delta_i$ is the upper or lower logarithmic error of point $i$,
chosen according to the sign of the deviation, and $\Delta_{\rm sys}$ is an optional
systematic floor in $\log_{10}(\sigma/m)$. The inferred cross sections scatter by more than
their quoted errors because of halo-to-halo diversity and the assumptions of
halo modeling; we therefore determine $\Delta_{\rm sys}$ for each dataset by requiring that
a model-independent power law $\sigma/m\propto v^{-n}$ fit the data with
$\chi^2/{\rm dof}=1$, and quote results both for $\Delta_{\rm sys}=0$ and for this value.
For the KTY set the best power law has $\chi^2=30.7$ for $16$ degrees of
freedom, which gives $\Delta_{\rm sys}=0.32$, i.e., a factor of $10^{0.32}\simeq2.1$ in
$\sigma/m$. The two group and cluster points are fitted exactly by a power
law, and we use $\Delta_{\rm sys}=0.32$ for all combinations.

At each point of the $(\mchi,\mphi)$ plane the coupling is set to
$\alpha^{\rm relic}(\mchi)$, so that the fit has only the two masses as
parameters. The upper limit on $\mchi$ follows from the profile
\begin{equation}
\Delta\chi^2(\mchi)=\min_{\mphi}\chi^2(\mchi,\mphi)-\chi^2_{\rm min},
\label{eq:profile}
\end{equation}
with $\Delta\chi^2=3.84$ and $9.00$ for $95\%$ and $99.7\%$ CL for one
parameter of interest. For comparison with regions in the plane we also give
the limits from the projection of the two-dimensional regions,
$\Delta\chi^2=6.18$ and $11.8$, which are more conservative. The minimization
in $\mphi$ is performed with a refinement around each grid minimum, since the
resonant islands are narrower than any practical grid.

\section{Physical origin of the mass limit}
\label{sec:origin}

The limit can be understood from the semi-classical regime, $\kappa\gg1$,
which applies to heavy DM at all but the lowest velocities. There the
viscosity cross section takes the form~\cite{Colquhoun:2020adl}
\begin{equation}
\sigma_V\simeq\frac{3\pi}{2\mphi^2}\,F_\pm(\beta),\qquad
\beta=\frac{2\alpha\,\mphi}{\mchi v_{\rm rel}^2},
\label{eq:semiclassical}
\end{equation}
with $F_\pm$ the universal functions of Ref.~\cite{Colquhoun:2020adl} for
attractive and repulsive potentials, and the factor $3/2$ from our
normalization of $\sigma_V$.
If the coupling is fixed by the relic abundance, $\alpha=c\,\mchi$, where
$c\equiv\alpha^{\rm relic}/\mchi$ varies only slowly with the mass
(Sec.~\ref{sec:relic}), and
\begin{equation}
\beta=\frac{2c\,\mphi}{v_{\rm rel}^2}
\end{equation}
is independent of the DM mass. The velocity at which the cross section turns
over, $v_t\sim(2c\,\mphi)^{1/2}$, is set by the data, which require the
transition to lie between galaxy and cluster velocities. This fixes
$\mphi\sim v_t^2/(2c)$ independently of $\mchi$. The normalization, on the
other hand,
\begin{equation}
\frac{\sigma_V}{\mchi}\simeq\frac{3\pi\,F_\pm(\beta)}{2\mchi\,\mphi^2}
\sim\frac{6\pi c^2F_\pm(\beta)}{\mchi\,v_t^4},
\label{eq:normalization}
\end{equation}
falls as $1/\mchi$. Heavier DM can recover the required cross section in
dwarf galaxies only by lowering $\mphi$, which moves the turnover to lower
velocities and spoils the fit to clusters. The data therefore bound $\mchi$
from above, and the bound requires the cluster data together with the
galaxies, which fix the normalization at low velocities.

The fits confirm this picture. In the resonant islands of the refined scan,
the best-fit mediator mass stays between $7$ and $10$~MeV while $\mchi$
increases from $20$ to $45$~GeV in case A and from $40$ to $80$~GeV in case
B. With $c\simeq(1.2$-$2.2)\times10^{-4}~{\rm GeV^{-1}}$ this corresponds to
$v_t\simeq400$-$600~\kms$, between the galaxies, at $\langle v\rangle\lesssim
180~\kms$, and the clusters, at $\langle v\rangle\gtrsim1200~\kms$.

\begin{figure}[!htb]
\centering
\includegraphics[width=\columnwidth]{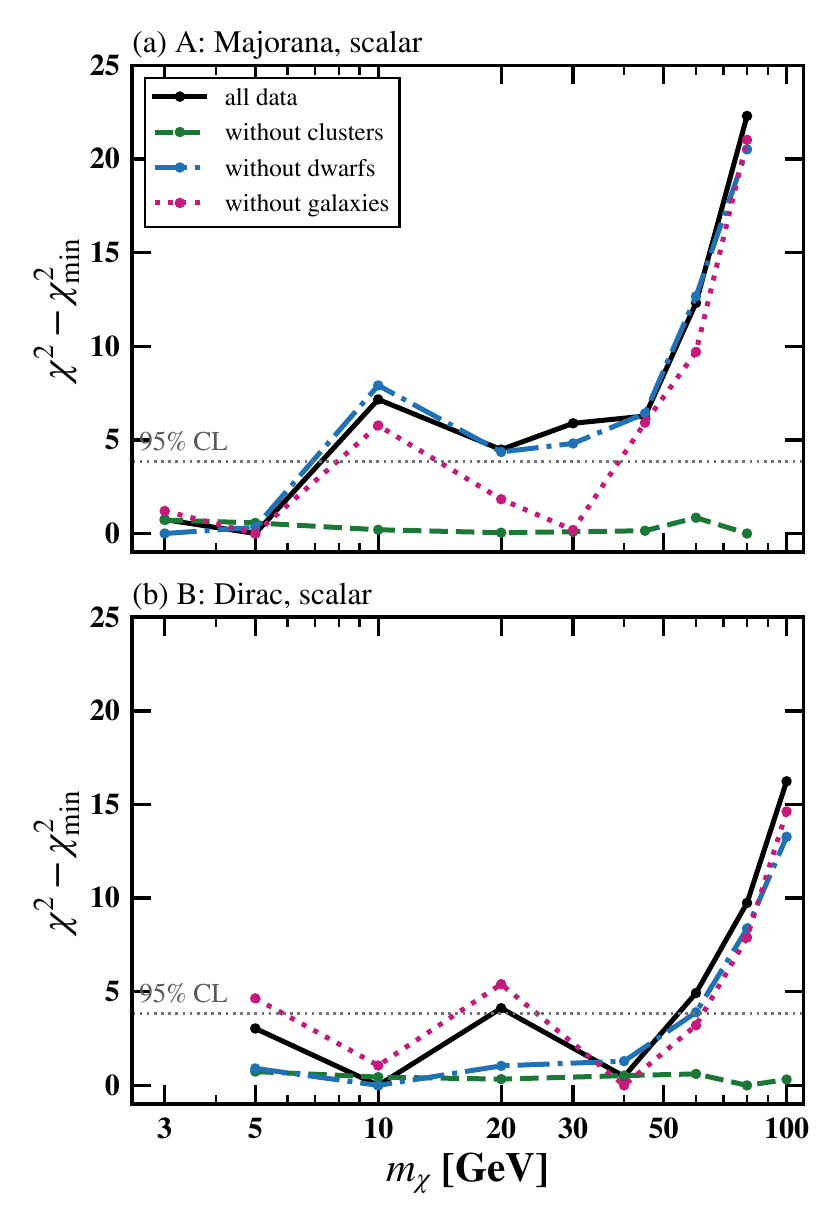}
\caption{Profile $\Delta\chi^2$ with one class of systems removed. Grey
dotted line: $95\%$ CL for one parameter.}
\label{fig:subsets}
\end{figure}

Figure~\ref{fig:subsets} shows the role of the clusters. Without the six clusters the
profile is flat, $\Delta\chi^2<1$ up to $80$-$100$~GeV, in both cases A and B.
Removing the dwarf galaxies leaves the profile almost unchanged; removing the
low-surface-brightness galaxies weakens the limit, noticeably for case A, but
does not remove it.

Equation~\eqref{eq:normalization} suggests that the limit scales roughly as
$c^2$, i.e., it is higher for a larger relic coupling. This places the
$p$-wave cases A and B above the $s$-wave case C, and the decoupled dark sector above the common-temperature history. The
numerical results confirm the ordering: the limit is about twice as high for
case B as for case A, whose coupling is smaller by a factor of $1.5$-$1.6$,
and case C,
with a coupling smaller by a further factor of five, has no viable region. The
dependence is weaker than $c^2$ because the resonant islands at large $b$
partly compensate the loss of normalization. The sign of the
potential enters through $F_\pm$, and spin statistics through the relative
weight of even and odd partial waves.

\section{Results}
\label{sec:results}

\subsection{Preferred regions}

\begin{figure}[!h]
\centering
\includegraphics[width=\columnwidth]{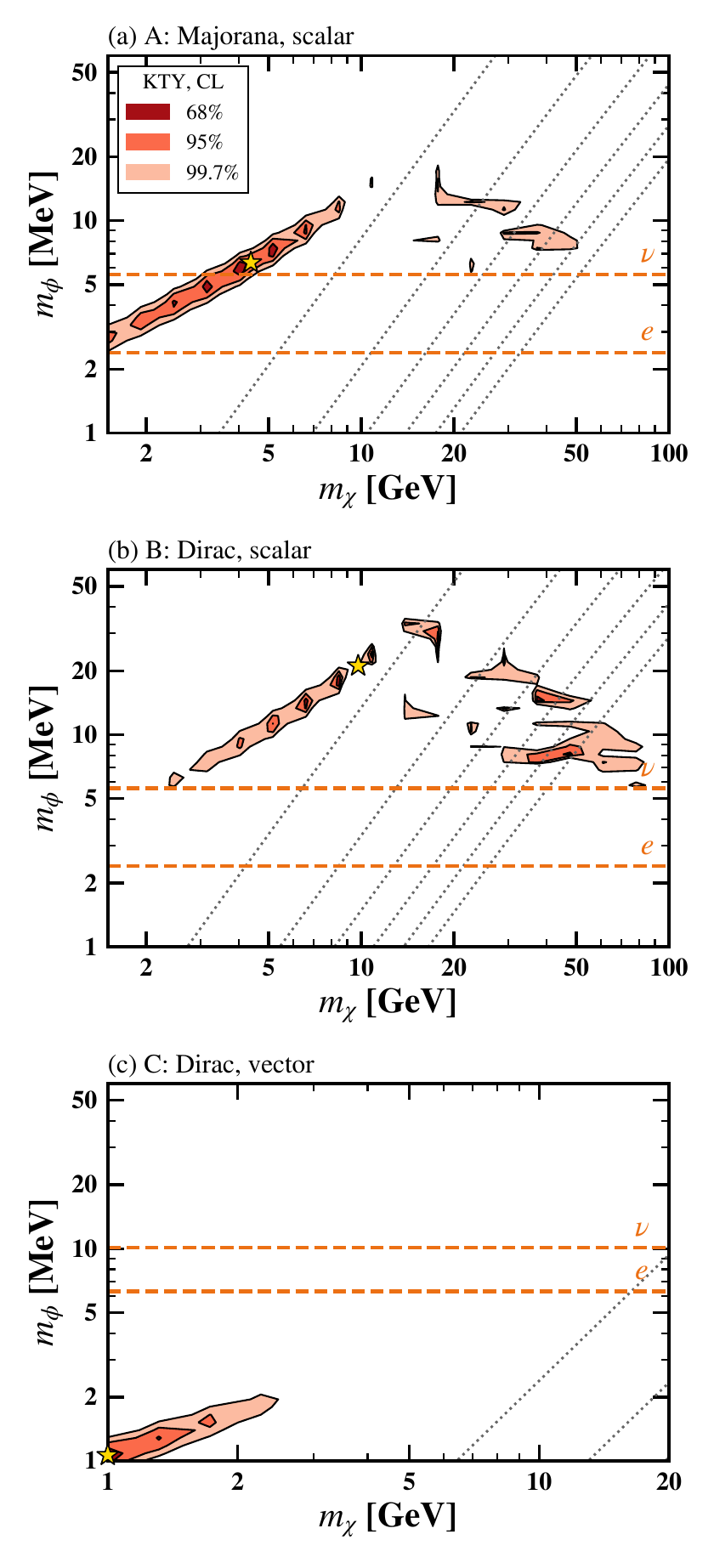}
\caption{Regions preferred by the KTY data, for two parameters. Star: best
fit; dotted: zero-energy resonances (Hulth\'en approximation); dashed:
lower bounds on $\mphi$ from $N_{\rm eff}$ (BBN and Planck) for a scalar
(a, b) or vector (c) mediator decaying into $e^+e^-$ ($e$) or neutrinos
($\nu$)~\cite{Sabti:2019mhn,Sabti:2021reh}.}
\label{fig:regions}
\end{figure}

Figure~\ref{fig:regions} shows the regions preferred by the KTY data in the
plane of DM and mediator masses, with the coupling fixed by the relic
abundance at each mass. In all three cases the preferred points form a band
along which the mediator mass grows with the DM mass:
$\mphi\simeq(1.3$-$2.0)\times10^{-3}\,\mchi$ for case A and
$(2.0$-$2.6)\times10^{-3}\,\mchi$ for case B, up to $\mchi\simeq11$~GeV, and
$\mphi\simeq10^{-3}\,\mchi$ for case C, up to $\mchi\simeq2.3$~GeV. Beyond the
band, the attractive cases A and B show isolated islands, at
$\mchi\simeq17$-$48$~GeV with $\mphi\simeq6$-$17$~MeV for case A and at
$\mchi\simeq14$-$78$~GeV with $\mphi\simeq6$-$33$~MeV for case B, at the
$99.7\%$ CL. The islands lie at a roughly constant mediator mass, as expected
from Sec.~\ref{sec:origin}, and do not follow the zero-energy resonances of
Sec.~\ref{sec:xsec} (dotted lines in Fig.~\ref{fig:regions}, drawn in the
Hulth\'en approximation $\alpha\mchi/\mphi=\pi^2n^2/6$), since the fit is set
by velocities at which the scattering is semi-classical.
The islands extend to larger masses for the distinguishable particles of case B than
for the identical particles of case A. Case C shows no islands within the
masses scanned. The best fits, listed in Table~\ref{tab:bestfit}, lie on the
band for all three cases, with $\chi^2/{\rm dof}=2.06$ for cases A and B. For
case C the best fit lies at the edge of the scan, $\mchi=1$~GeV and
$\mphi\simeq1$~MeV, below the $N_{\rm eff}$ bound.

\begin{table}[!h]
\begin{ruledtabular}
\begin{tabular}{ccccc}
Case & $\mchi$ [GeV] & $\mphi$ [MeV] & $\alpha$ & $\chi^2/{\rm dof}$ \\
\hline
A & $4.4$ & $6.4$ & $6.0\times10^{-4}$ & $2.06$ \\
B & $9.8$ & $21.1$ & $2.2\times10^{-3}$ & $2.06$ \\
C & $1.0$ & $1.1$ & $4.0\times10^{-5}$ & $2.21$ \\
\end{tabular}
\end{ruledtabular}
\caption{Best fits to the KTY data ($16$ degrees of freedom).}
\label{tab:bestfit}
\end{table}

\subsection{Upper limits on the dark matter mass}

\begin{figure}[!h]
\centering
\includegraphics[width=\columnwidth]{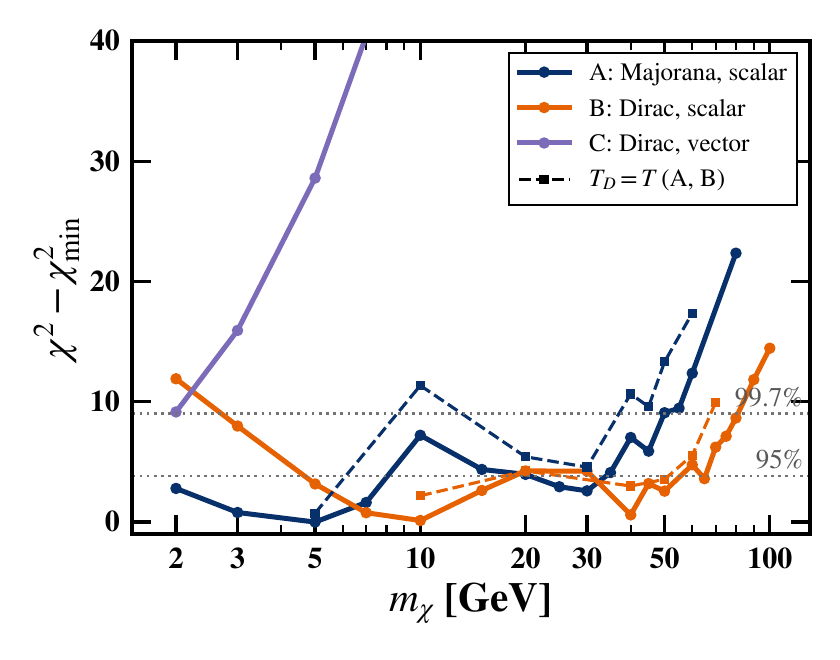}
\caption{Profile $\Delta\chi^2$ relative to the best fit of cases A and B.}
\label{fig:profile}
\end{figure}

Figure~\ref{fig:profile} shows the profile $\Delta\chi^2(\mchi)$ of
Eq.~\eqref{eq:profile} for cases A and B, and Table~\ref{tab:limits} lists
the resulting upper limits on $\mchi$ at $95\%$ and $99.7\%$ CL for all
dataset combinations. Because of the resonant islands, the profile is not
monotonic: for case A it rises above $\Delta\chi^2=3.84$ near $\mchi=10$~GeV,
between the main band and the first islands, and falls again before the final rise at $34$~GeV. A common temperature lowers the coupling of case A by up to
$20\%$ and its limits from KTY to $30$ ($45$)~GeV, computed on a coarser grid in
$\mphi$, while the $95\%$ CL limit of case B changes by less than $10\%$, to
$61$~GeV; this run extends only to $70$~GeV. The projected two-dimensional thresholds give $45$ ($59$)~GeV
for case A and $70$ ($90$)~GeV for case B from KTY, and $35$ ($48$)~GeV and
$62$ ($74$)~GeV from KTY with the groups.

The systematic floor reduces the weight of the clusters, and the limits from
KTY rise to $57$~GeV for case A and $88$~GeV for case B at $95\%$ CL, with no
$99.7\%$ CL limit within the masses scanned. The refined best fits of Table~\ref{tab:bestfit} lower $\chi^2_{\rm min}$
by at most $0.15$ relative to the grid and move the limits from KTY by
less than $1$~GeV.

\begin{table}[!h]
\begin{ruledtabular}
\begin{tabular}{lcc}
Dataset & Case A & Case B \\
\hline
KTY            & $34$ ($50$) & $66$ ($81$) \\
KTY, floor     & $57$ ($>60$) & $88$ ($>100$) \\
G\&C           & $>60$ ($>60$) & $>100$ ($>100$) \\
KTY + G        & $27$ ($41$) & $48$ ($69$) \\
KTY + G, floor & $46$ ($>60$) & $71$ ($>100$) \\
KTY$_{\rm nc}$ + G\&C & $26$ ($36$) & $34$ ($47$) \\
KTY$_{\rm nc}$ + G\&C, floor & $37$ ($>60$) & $49$ ($>100$) \\
\end{tabular}
\end{ruledtabular}
\caption{Upper limits on $\mchi$ in GeV at $95\%$ ($99.7\%$) CL for the
decoupled dark sector. G: groups; G\&C: groups and
clusters~\cite{Sagunski:2020spe}; KTY$_{\rm nc}$: KTY without clusters; floor:
$\Delta_{\rm sys}=0.32$; $>$: no limit within the masses scanned.}
\label{tab:limits}
\end{table}

The model of Ref.~\cite{Dutta:2026alj}, a pseudo-Dirac pair of Majorana states
whose heavier member decays before structure forms, combines the relic
abundance of case B with the self-scattering of case A: both states, with four
degrees of freedom in total, are present at freeze-out, while only the lighter
one scatters in halos. Its limit of $70$~GeV, obtained from the projection of
the two-dimensional regions, agrees with the value for case B with the same
threshold. Our relic coupling for case B is within $2.3\%$ of that of
Ref.~\cite{Dutta:2026alj} at its best-fit point, the difference reflecting the
mass splitting of the pseudo-Dirac pair.

\subsection{Dependence on the datasets}

\begin{figure}[!h]
\centering
\includegraphics[width=\columnwidth]{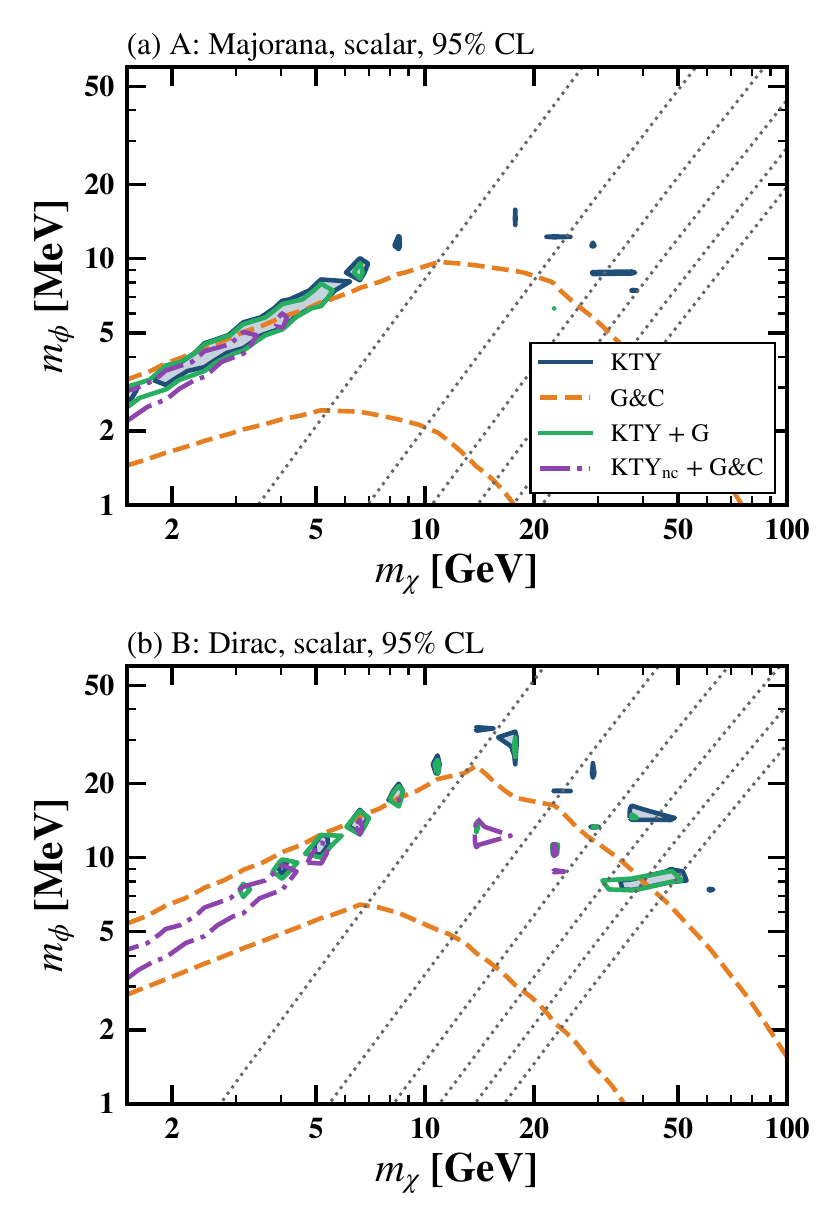}
\caption{Regions preferred at $95\%$ CL (two parameters) by each
combination of datasets. Dotted: zero-energy resonances, as in
Fig.~\ref{fig:regions}.}
\label{fig:datasets}
\end{figure}

Figure~\ref{fig:datasets} compares the regions preferred by the individual
datasets. The groups and clusters alone allow a wide range of mediator masses
at every DM mass, which contains the KTY band. Adding the groups to the KTY
set removes most of the islands of case A, while for case B islands remain up
to about $50$~GeV.
The group and cluster cross sections alone are reproduced over the whole
mass range, with $\Delta\chi^2<3.84$ up to $60$~GeV for case A and $100$~GeV
for case B, so they do not constrain the mass on their own. The groups lie
between the galaxies and the clusters in velocity and agree with a cross
section that falls with velocity. Added to the KTY set, they exclude the
heavier masses more strongly: the limits move from $34$ ($50$) to $27$
($41$)~GeV for case A and from $66$ ($81$) to $48$ ($69$)~GeV for case B.
Replacing the KTY clusters by the analysis of the same clusters in
Ref.~\cite{Sagunski:2020spe}, together with the groups, gives $26$ ($36$)~GeV
and $34$ ($47$)~GeV, so the limit does not rely on one particular analysis of
the cluster data.

\section{Constraints on the mediator}
\label{sec:cosmo}

The constraints on the light mediator depend on how it decays, which is
beyond the minimal setup of Sec.~\ref{sec:models}. We therefore show them as
overlays rather than including them in the likelihood.

\emph{Big Bang nucleosynthesis and $N_{\rm eff}$}: A mediator that decays into
SM particles must do so before nucleosynthesis~\cite{Hufnagel:2017dgo}, and one lighter than a few MeV
that decays into neutrinos or electrons after neutrino decoupling changes the
effective number of neutrino species. If the mediator decays fast enough to
stay in equilibrium with electrons or neutrinos, BBN and Planck data require
$\mphi>2.4$~MeV ($5.6$~MeV) for a real scalar decaying into $e^+e^-$
(neutrinos), and $\mphi>6.3$~MeV ($10.1$~MeV) for a
vector~\cite{Escudero:2018mvt,Sabti:2019mhn,Sabti:2021reh}. We show these bounds in
Fig.~\ref{fig:regions}. In case A the bound for decays into neutrinos removes
the part of the band with $\mchi\lesssim3$~GeV, and the bound for decays into
electrons none of it. The preferred regions of case B, and the islands of both
cases, lie above both bounds, so the mass limits are unchanged. In case C all
preferred points lie below both bounds.

\emph{Direct detection}: Direct detection requires a coupling of the mediator
to the SM, which the limits above do not assume. We consider the scalar
mediator of cases A and B; case C fits the data only below the $N_{\rm eff}$
bound. For a scalar, the minimal choice is mixing with the Higgs boson, with
angle $\theta$, through which $\phi$ also decays into
$e^+e^-$~\cite{Winkler:2018qyg} with width
\begin{equation}
\Gamma(\phi\to e^+e^-)=\theta^2\,\frac{m_e^2}{v_h^2}\,\frac{\mphi}{8\pi}
\left(1-\frac{4m_e^2}{\mphi^2}\right)^{3/2},
\label{eq:Gamma_ee}
\end{equation}
with $v_h=246$~GeV. The decay must occur before nucleosynthesis,
$\tau_\phi<1$~s~\cite{Kaplinghat:2013yxa}, which requires
$\theta\gtrsim(1$-$4)\times10^{-5}$ for the mediator masses preferred by the
data. The same mixing induces spin-independent scattering on nuclei, with the
DM-nucleon cross section at zero momentum transfer
\begin{equation}
\sigma_n=\frac{\mu_n^2\,y^2\theta^2}{\pi\,\mphi^4}\left(\frac{f_Nm_n}{v_h}\right)^2,
\label{eq:sigma_n}
\end{equation}
where $\mu_n$ is the DM-nucleon reduced mass and $m_n$ the nucleon mass. Since
the momentum transfer $q$ in xenon is comparable to $\mphi$, the rate is
reduced by the propagator factor $[\mphi^2/(q^2+\mphi^2)]^2$, which we include
by comparing $\sigma_n^{\rm eff}=\mathcal R\,\sigma_n$ with the published
limits, where
\begin{equation}
\mathcal R=\frac{\int dE_R\,\epsilon(E_R)\,F^2(q)\,\eta(v_{\rm min})
\left[\mphi^2/(q^2+\mphi^2)\right]^2}
{\int dE_R\,\epsilon(E_R)\,F^2(q)\,\eta(v_{\rm min})},
\label{eq:Rprop}
\end{equation}
with $q=(2m_NE_R)^{1/2}$, $v_{\rm min}=q/(2\mu_N)$, $m_N$ and $\mu_N$ the mass of
the xenon nucleus and the DM-nucleus reduced mass, $\epsilon$ the efficiency of
each experiment, $F$ the form factor, $\eta$ the mean inverse speed of the
standard halo model, and the denominator replaced by the
$(\mphi/q)^4$-weighted rate for limits quoted for a light mediator. The largest
allowed mixing is then $\theta^2_{\rm max}=\sigma_{\rm lim}/(\mathcal R\,\sigma_n|_{\theta=1})$. We use the
Helm form factor~\cite{Lewin:1995rx}, the standard halo model with the
parameters of Ref.~\cite{Baxter:2021pqo}, and the Higgs-nucleon coupling
$f_N=0.30$~\cite{Cline:2013gha}, and compare with
LZ~\cite{LZ:2024zvo,LZ:2025light} and
XENONnT~\cite{XENON:2025vwd,XENON:2024hup}.

\begin{figure}[!h]
\centering
\includegraphics[width=\columnwidth]{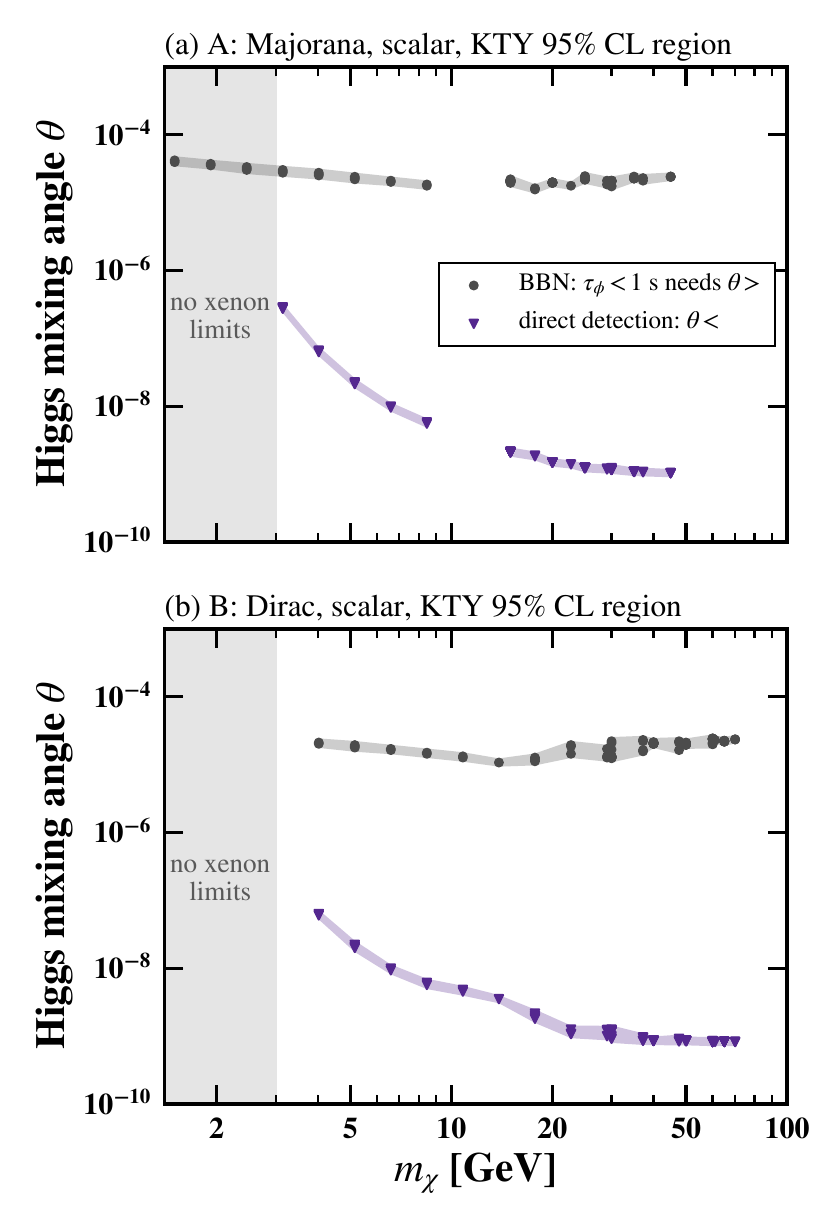}
\caption{Higgs mixing required by BBN and allowed by direct detection in
the KTY $95\%$ CL regions. Bands: range at each DM mass.}
\label{fig:portal}
\end{figure}

Figure~\ref{fig:portal} shows that
for all points of the KTY $95\%$ CL regions above $3$~GeV, direct detection
requires $\theta\lesssim3\times10^{-7}$, at each point about two orders of
magnitude or more below the BBN requirement. Higgs mixing therefore cannot be
the only coupling of the mediator to the SM, in agreement with
Refs.~\cite{Kaplinghat:2013yxa,Kouvaris:2014uoa,Kainulainen:2015sva,Bringmann:2016din};
the mediator must decay into neutrinos or dark
radiation~\cite{vandenAarssen:2012vpm,Hambye:2019tjt,Wang:2026cyl}, for which the
$N_{\rm eff}$ bound above applies.

\emph{Cosmic microwave background (CMB)}: In case C, annihilation is $s$-wave and
Sommerfeld enhanced at recombination; if the mediator decays into visible
particles, the energy injection excludes the light-mediator SIDM parameter
space~\cite{Bringmann:2016din,Planck:2018vyg}. Case C is therefore viable only
if the mediator decays into neutrinos or dark radiation. In cases A and B
annihilation is $p$-wave: at recombination, $v\ll\mphi/\mchi$, the Sommerfeld
factor saturates and the rate is suppressed by $v^2$, so the CMB constraint
is weak. Moreover, as shown above, the mediator of cases A and B must decay into
neutrinos or dark radiation, which inject little energy into the plasma. Since
case C fits the data only below the $N_{\rm eff}$ bound, we do not quantify
the CMB constraint further.

\emph{Bullet Cluster}: The survival of the subcluster in 1E~0657$-$56 bounds
$\sigma/m$ at relative velocities of several thousand
$\kms$~\cite{Markevitch:2003at,Randall:2008ppe}. Within the regions of
Fig.~\ref{fig:regions}, $\sigma/m\le0.14~\cmg$ already at $1900~\kms$, and
less at the higher collision velocity, well below the bound
$\sigma/m<1.25~\cmg$ ($68\%$ CL) of Ref.~\cite{Randall:2008ppe}; the
constraint is therefore weaker than that of the cluster data in the fit.

\section{Discussion and conclusions}
\label{sec:discussion}

In this work, we have asked how heavy thermal self-interacting dark matter can be when the
coupling that sets its self-interaction also fixes its relic abundance.
Computing the self-scattering cross sections from converged partial waves at
the relic coupling, and fitting the cross sections inferred from dwarf
galaxies to galaxy clusters, we find $\mchi<34$~GeV for Majorana and
$\mchi<66$~GeV for Dirac dark matter with a scalar mediator at $95\%$ CL,
while Dirac dark matter with a vector mediator fits the data only below the
$N_{\rm eff}$ bound. 

The limits apply to any model in which the DM freezes
out by annihilation into the mediator that also mediates its self-interaction,
independently of how the mediator couples to the SM. Thermal SIDM of this kind heavier than about $57$~GeV (Majorana) or $88$~GeV (Dirac, with a
scalar mediator) is therefore
disfavored at $95\%$ CL even with the systematic floor. Heavier SIDM requires
breaking the relation between coupling and mass: additional annihilation
channels, which allow a smaller coupling to the mediator; non-thermal
production~\cite{Bernal:2015ova}; or a non-standard expansion history at
freeze-out~\cite{Dutta:2023nsc}. For direct
detection, the best fits lie at $\mchi\simeq4$-$10$~GeV with mediator masses
of $6$-$21$~MeV, where scattering through the light mediator enhances nuclear
recoils at low energies~\cite{DelNobile:2015uua}.

If the DM is asymmetric, the coupling is no longer fixed
by the relic abundance but only bounded from below, and the limit derived
here does not apply. Asymmetric SIDM with a light mediator, in which the
relic abundance is set by a primordial asymmetry, is therefore the natural
route to heavier SIDM~\cite{Petraki:2014uza,Dutta:2022knf,Borah:2024wos,Dutta:2025xlv}.

The inferred cross sections depend on the modeling of halos,
including the role of baryons and the possibility of gravothermal core
collapse~\cite{Balberg:2002ue,Essig:2018pzq}, which can make a large cross
section mimic a cuspy profile. The systematic floor of Eq.~\eqref{eq:chi2} and
the comparison of independent datasets are meant to quantify this
uncertainty. The limits change by at most about $15\%$ between the two
thermal histories and by up to about $30\%$ between the one-parameter and
projected two-dimensional thresholds. They depend, however, entirely on the
cluster data, and a revision of the cluster cross sections would move them
accordingly. Galaxy groups, at velocities between galaxies and clusters,
strengthen the limits by $15$-$30\%$, a different analysis of the same
clusters strengthens them further, and a systematic floor of $0.32$ in $\log_{10}(\sigma/m)$
relaxes them to $57$~GeV and $88$~GeV. Lensing and X-ray measurements of cluster and group
density profiles, SIDM simulations that include baryons, and
low-threshold direct-detection experiments sensitive to the
$4$-$10$~GeV best-fit region can sharpen these limits and
test the remaining window of thermal SIDM directly.

\begin{acknowledgments}
All computations and figures were produced in Python with
NumPy~\cite{Harris:2020xlr}, SciPy~\cite{Virtanen:2019joe} and
Matplotlib~\cite{Hunter:2007ouj}.
\end{acknowledgments}

\appendix

\section{Numerical method}
\label{app:numerics}

We integrate Eq.~\eqref{eq:schroedinger} for all partial waves at once, as
one linear system, with an adaptive eighth-order Runge--Kutta scheme (DOP853) at
relative tolerance $10^{-10}$, and match to Riccati--Bessel functions at
$x_{\rm max}=30+\ln\max(b,1)$, where the potential is suppressed by $e^{-30}$:
with $z=\kappa x_{\rm max}$, $\hat\jmath_\ell(z)=zj_\ell(z)$ and
$\hat n_\ell(z)=zy_\ell(z)$,
\begin{equation}
\tan\delta_\ell=\frac{\hat\jmath_\ell(z)\,u_\ell'-\kappa\,\hat\jmath_\ell'(z)\,u_\ell}
{\hat n_\ell(z)\,u_\ell'-\kappa\,\hat n_\ell'(z)\,u_\ell},
\label{eq:matching}
\end{equation}
which follows from $u_\ell\propto\hat\jmath_\ell\cos\delta_\ell-\hat n_\ell\sin\delta_\ell$ outside the potential.
For $\ell<10$ the regular solution starts from its small-$x$ expansion,
$u_\ell\propto x^{\ell+1}[1\mp bx/(2\ell+2)]$. Higher partial waves start
inside the centrifugal barrier, at $\kappa x=\ell/5$ for $\ell<300$, $\ell/2$
for $\ell<1000$ and $0.8\,\ell$ above, with the WKB slope of the growing
solution, so that their growth through the barrier stays within double
precision. Unlike the variable phase method~\cite{Calogero:1967}, this
integration remains stable when the phase shift jumps by $\pi$ at low velocity
and large $b$. Where the variable phase method converges ($b=0.9$-$250$,
$\kappa=0.03$-$20$), the two agree to better than $10^{-7}$~rad. We include
partial waves up to $L=\kappa[8+\ln\max(b,1)]+40$, and use the Born phase
shifts, $\delta_\ell=(b/2\kappa)\,Q_\ell(1+1/2\kappa^2)$, for all $\ell$ beyond
the last one with $|\delta_\ell^{\rm Born}|>0.01$, plus a margin of five. The
repulsive potential is treated in the same way with the sign of $b$ reversed.
Tightening each of these choices (tolerance $10^{-12}$, Born threshold
$10^{-3}$, $1.5\,L$) at the three best fits of Table~\ref{tab:bestfit} and at
two points in the resonant islands with $b=22$ and $96$ changes
$\sigma_V/m$ by at most $10^{-5}$ and $\chi^2$ by at most $3\times10^{-6}$.

\bibliography{refs}

@article{Spergel:1999mh,
  author  = {Spergel, David N. and Steinhardt, Paul J.},
  title   = {{Observational evidence for self-interacting cold dark matter}},
  journal = {Phys. Rev. Lett.}, volume = {84}, pages = {3760}, year = {2000},
  eprint  = {astro-ph/9909386}, archivePrefix = {arXiv}
}

@article{Tulin:2017ara,
  author  = {Tulin, Sean and Yu, Hai-Bo},
  title   = {{Dark Matter Self-interactions and Small Scale Structure}},
  journal = {Phys. Rept.}, volume = {730}, pages = {1--57}, year = {2018},
  eprint  = {1705.02358}, archivePrefix = {arXiv}
}

@article{Bullock:2017xww,
  author  = {Bullock, James S. and Boylan-Kolchin, Michael},
  title   = {{Small-Scale Challenges to the $\Lambda$CDM Paradigm}},
  journal = {Ann. Rev. Astron. Astrophys.}, volume = {55}, pages = {343}, year = {2017},
  eprint  = {1707.04256}, archivePrefix = {arXiv}
}

@article{Kaplinghat:2015aga,
  author  = {Kaplinghat, Manoj and Tulin, Sean and Yu, Hai-Bo},
  title   = {{Dark Matter Halos as Particle Colliders: Unified Solution to Small-Scale Structure Puzzles from Dwarfs to Clusters}},
  journal = {Phys. Rev. Lett.}, volume = {116}, pages = {041302}, year = {2016},
  eprint  = {1508.03339}, archivePrefix = {arXiv}
}

@article{Tulin:2013teo,
  author  = {Tulin, Sean and Yu, Hai-Bo and Zurek, Kathryn M.},
  title   = {{Beyond Collisionless Dark Matter: Particle Physics Dynamics for Dark Matter Halo Structure}},
  journal = {Phys. Rev. D}, volume = {87}, pages = {115007}, year = {2013},
  eprint  = {1302.3898}, archivePrefix = {arXiv}
}

@article{Bringmann:2016din,
  author  = {Bringmann, Torsten and Kahlhoefer, Felix and Schmidt-Hoberg, Kai and Walia, Parampreet},
  title   = {{Strong constraints on self-interacting dark matter with light mediators}},
  journal = {Phys. Rev. Lett.}, volume = {118}, pages = {141802}, year = {2017},
  eprint  = {1612.00845}, archivePrefix = {arXiv}
}

@article{Planck:2018vyg,
  author  = {Aghanim, N. and others},
  collaboration = {Planck},
  title   = {{Planck 2018 results. VI. Cosmological parameters}},
  journal = {Astron. Astrophys.}, volume = {641}, pages = {A6}, year = {2020},
  eprint  = {1807.06209}, archivePrefix = {arXiv}
}

@article{Griest:1990kh,
  author  = {Griest, Kim and Seckel, David},
  title   = {{Three exceptions in the calculation of relic abundances}},
  journal = {Phys. Rev. D}, volume = {43}, pages = {3191--3203}, year = {1991}
}

@article{Saikawa:2018rcs,
  author  = {Saikawa, Ken'ichi and Shirai, Satoshi},
  title   = {{Primordial gravitational waves, precisely: The role of thermodynamics in the Standard Model}},
  journal = {JCAP}, volume = {2018}, number = {05}, pages = {035}, year = {2018},
  eprint  = {1803.01038}, archivePrefix = {arXiv}
}

@book{Calogero:1967,
  author    = {Calogero, Francesco},
  title     = {{Variable Phase Approach to Potential Scattering}},
  publisher = {Academic Press}, address = {New York}, year = {1967}
}

@article{Colquhoun:2020adl,
  author  = {Colquhoun, Brian and Heeba, Saniya and Kahlhoefer, Felix and Sagunski, Laura and Tulin, Sean},
  title   = {{Semiclassical regime for dark matter self-interactions}},
  journal = {Phys. Rev. D}, volume = {103}, pages = {035006}, year = {2021},
  eprint  = {2011.04679}, archivePrefix = {arXiv}
}

@article{Girmohanta:2022dog,
  author  = {Girmohanta, Sudhakantha and Shrock, Robert},
  title   = {{Fitting a self-interacting dark matter model to data ranging from satellite galaxies to galaxy clusters}},
  journal = {Phys. Rev. D}, volume = {107}, pages = {063006}, year = {2023},
  doi     = {10.1103/PhysRevD.107.063006},
  eprint  = {2210.01132}, archivePrefix = {arXiv}
}

@article{Chu:2018fzy,
  author  = {Chu, Xiaoyong and Garcia-Cely, Camilo and Murayama, Hitoshi},
  title   = {{Velocity Dependence from Resonant Self-Interacting Dark Matter}},
  journal = {Phys. Rev. Lett.}, volume = {122}, pages = {071103}, year = {2019},
  doi     = {10.1103/PhysRevLett.122.071103},
  eprint  = {1810.04709}, archivePrefix = {arXiv}
}

@article{Oh:2010ea,
  author  = {Oh, Se-Heon and de Blok, W. J. G. and Brinks, Elias and Walter, Fabian and Kennicutt, Jr., Robert C.},
  title   = {{Dark and luminous matter in THINGS dwarf galaxies}},
  journal = {Astron. J.}, volume = {141}, pages = {193}, year = {2011},
  doi     = {10.1088/0004-6256/141/6/193},
  eprint  = {1011.0899}, archivePrefix = {arXiv}
}

@article{KuziodeNaray:2007qi,
  author  = {Kuzio de Naray, Rachel and McGaugh, Stacy S. and de Blok, W. J. G.},
  title   = {{Mass Models for Low Surface Brightness Galaxies with High Resolution Optical Velocity Fields}},
  journal = {Astrophys. J.}, volume = {676}, pages = {920}, year = {2008},
  doi     = {10.1086/527543},
  eprint  = {0712.0860}, archivePrefix = {arXiv}
}

@article{Newman:2012nw,
  author  = {Newman, Andrew B. and Treu, Tommaso and Ellis, Richard S. and Sand, David J. and Nipoti, Carlo and Richard, Johan and Jullo, Eric},
  title   = {{The Density Profiles of Massive, Relaxed Galaxy Clusters. I. The Total Density Over Three Decades in Radius}},
  journal = {Astrophys. J.}, volume = {765}, pages = {24}, year = {2013},
  doi     = {10.1088/0004-637X/765/1/24},
  eprint  = {1209.1391}, archivePrefix = {arXiv}
}

@article{Newman:2012nv,
  author  = {Newman, Andrew B. and Treu, Tommaso and Ellis, Richard S. and Sand, David J.},
  title   = {{The Density Profiles of Massive, Relaxed Galaxy Clusters. II. Separating Luminous and Dark Matter in Cluster Cores}},
  journal = {Astrophys. J.}, volume = {765}, pages = {25}, year = {2013},
  doi     = {10.1088/0004-637X/765/1/25},
  eprint  = {1209.1392}, archivePrefix = {arXiv}
}

@article{Harris:2020xlr,
  author  = {Harris, Charles R. and others},
  title   = {{Array programming with {NumPy}}},
  journal = {Nature}, volume = {585}, pages = {357}, year = {2020},
  doi     = {10.1038/s41586-020-2649-2}
}

@article{Virtanen:2019joe,
  author  = {Virtanen, Pauli and others},
  title   = {{SciPy} 1.0: Fundamental Algorithms for Scientific Computing in {Python}},
  journal = {Nature Methods}, volume = {17}, pages = {261}, year = {2020},
  doi     = {10.1038/s41592-019-0686-2}
}

@article{Hisano:2003ec,
  author  = {Hisano, Junji and Matsumoto, Shigeki and Nojiri, Mihoko M.},
  title   = {{Explosive dark matter annihilation}},
  journal = {Phys. Rev. Lett.}, volume = {92}, pages = {031303}, year = {2004},
  eprint  = {hep-ph/0307216}, archivePrefix = {arXiv}
}

@article{ArkaniHamed:2008qn,
  author  = {Arkani-Hamed, Nima and Finkbeiner, Douglas P. and Slatyer, Tracy R. and Weiner, Neal},
  title   = {{A Theory of Dark Matter}},
  journal = {Phys. Rev. D}, volume = {79}, pages = {015014}, year = {2009},
  eprint  = {0810.0713}, archivePrefix = {arXiv}
}

@article{Feng:2008mu,
  author  = {Feng, Jonathan L. and Tu, Huitzu and Yu, Hai-Bo},
  title   = {{Thermal Relics in Hidden Sectors}},
  journal = {JCAP}, volume = {2008}, number = {10}, pages = {043}, year = {2008},
  eprint  = {0808.2318}, archivePrefix = {arXiv}
}

@article{Balberg:2002ue,
  author  = {Balberg, Shmuel and Shapiro, Stuart L. and Inagaki, Shogo},
  title   = {{Self-interacting dark matter halos and the gravothermal catastrophe}},
  journal = {Astrophys. J.}, volume = {568}, pages = {475}, year = {2002},
  eprint  = {astro-ph/0110561}, archivePrefix = {arXiv}
}

@article{Essig:2018pzq,
  author  = {Essig, Rouven and McDermott, Samuel D. and Yu, Hai-Bo and Zhong, Yi-Ming},
  title   = {{Constraining Dissipative Dark Matter Self-Interactions}},
  journal = {Phys. Rev. Lett.}, volume = {123}, pages = {121102}, year = {2019},
  eprint  = {1809.01144}, archivePrefix = {arXiv}
}

@misc{Dutta:2026alj,
    author = "Dutta, Manoranjan",
    title = "{Self-interacting dark matter and neutrino masses from MeV-scale lepton-number breaking}",
    eprint = "2611.13617",
    archivePrefix = "arXiv",
    month = "11",
    year = "2026"
}

@article{Correa:2020qam,
  author  = {Correa, Camila A.},
  title   = {{Constraining velocity-dependent self-interacting dark matter with the {Milky Way}'s dwarf spheroidal galaxies}},
  journal = {Mon. Not. Roy. Astron. Soc.}, volume = {503}, pages = {920}, year = {2021},
  eprint  = {2007.02958}, archivePrefix = {arXiv}
}

@article{Sagunski:2020spe,
  author  = {Sagunski, Laura and Gad-Nasr, Sophia and Colquhoun, Brian and Robertson, Andrew and Tulin, Sean},
  title   = {{Velocity-dependent Self-interacting Dark Matter from Groups and Clusters of Galaxies}},
  journal = {JCAP}, volume = {2021}, number = {01}, pages = {024}, year = {2021},
  eprint  = {2006.12515}, archivePrefix = {arXiv}
}

@article{Valli:2017ktb,
  author  = {Valli, Martina and Yu, Hai-Bo},
  title   = {{Dark matter self-interactions from the internal dynamics of dwarf spheroidals}},
  journal = {Nature Astron.}, volume = {2}, pages = {907}, year = {2018},
  eprint  = {1711.03502}, archivePrefix = {arXiv}
}

@article{Dutta:2022knf,
  author  = {Dutta, Manoranjan and Narendra, Nimmala and Sahu, Narendra and Shil, Sudhakar},
  title   = {{Asymmetric self-interacting dark matter via {Dirac} leptogenesis}},
  journal = {Phys. Rev. D}, volume = {106}, pages = {095017}, year = {2022},
  doi     = {10.1103/PhysRevD.106.095017},
  eprint  = {2202.04704}, archivePrefix = {arXiv}
}

@article{Bellazzini:2013foa,
  author  = {Bellazzini, Brando and Cliche, Mathieu and Tanedo, Philip},
  title   = {{Effective theory of self-interacting dark matter}},
  journal = {Phys. Rev. D}, volume = {88}, pages = {083506}, year = {2013},
  eprint  = {1307.1129}, archivePrefix = {arXiv},
  doi     = {10.1103/PhysRevD.88.083506}
}

@article{Sabti:2019mhn,
    author = "Sabti, Nashwan and Alvey, James and Escudero, Miguel and Fairbairn, Malcolm and Blas, Diego",
    title = "{Refined bounds on MeV-scale thermal dark sectors from BBN and the CMB}",
    eprint = "1910.01649",
    archivePrefix = "arXiv",
    doi = "10.1088/1475-7516/2020/01/004",
    journal = "JCAP",
    volume = "2020", number = "01",
    pages = "004",
    year = "2020"
}

@article{Sabti:2021reh,
    author = "Sabti, Nashwan and Alvey, James and Escudero, Miguel and Fairbairn, Malcolm and Blas, Diego",
    title = "{Addendum: Refined bounds on MeV-scale thermal dark sectors from BBN and the CMB}",
    eprint = "2107.11232",
    archivePrefix = "arXiv",
    doi = "10.1088/1475-7516/2021/08/A01",
    journal = "JCAP",
    volume = "2021", number = "08",
    pages = "A01",
    year = "2021"
}

@article{Markevitch:2003at,
    author = "Markevitch, M. and Gonzalez, A. H. and Clowe, D. and Vikhlinin, A. and David, L. and Forman, W. and Jones, C. and Murray, S. and Tucker, W.",
    title = "{Direct constraints on the dark matter self-interaction cross-section from the merging galaxy cluster 1E0657-56}",
    eprint = "astro-ph/0309303",
    archivePrefix = "arXiv",
    doi = "10.1086/383178",
    journal = "Astrophys. J.",
    volume = "606",
    pages = "819--824",
    year = "2004"
}

@article{Randall:2008ppe,
    author = "Randall, Scott W. and Markevitch, Maxim and Clowe, Douglas and Gonzalez, Anthony H. and Bradac, Marusa",
    title = "{Constraints on the Self-Interaction Cross-Section of Dark Matter from Numerical Simulations of the Merging Galaxy Cluster 1E 0657-56}",
    eprint = "0704.0261",
    archivePrefix = "arXiv",
    doi = "10.1086/587859",
    journal = "Astrophys. J.",
    volume = "679",
    pages = "1173--1180",
    year = "2008"
}

@article{LZ:2024zvo,
  author  = {Aalbers, J. and others},
  collaboration = {LZ},
  title   = {{Dark Matter Search Results from 4.2 Tonne-Years of Exposure of the LUX-ZEPLIN (LZ) Experiment}},
  journal = {Phys. Rev. Lett.}, volume = {135}, pages = {011802}, year = {2025},
  eprint  = {2410.17036}, archivePrefix = {arXiv}
}

@article{XENON:2025vwd,
  author  = {Aprile, E. and others},
  collaboration = {XENON},
  title   = {{WIMP Dark Matter Search Using a 3.1 Tonne-Year Exposure of the XENONnT Experiment}},
  journal = {Phys. Rev. Lett.}, volume = {135}, pages = {221003}, year = {2025},
  eprint  = {2502.18005}, archivePrefix = {arXiv}
}

@article{XENON:2024hup,
  author  = {Aprile, E. and others},
  collaboration = {XENON},
  title   = {{First Search for Light Dark Matter in the Neutrino Fog with XENONnT}},
  journal = {Phys. Rev. Lett.}, volume = {134}, number = {11}, pages = {111802}, year = {2025},
  eprint  = {2409.17868}, archivePrefix = {arXiv}, doi = {10.1103/PhysRevLett.134.111802}
}

@article{LZ:2025light,
  author  = {Akerib, D. S. and others},
  collaboration = {LZ},
  title   = {{Searches for Light Dark Matter and Evidence of Coherent Elastic Neutrino-Nucleus Scattering of Solar Neutrinos with the LUX-ZEPLIN (LZ) Experiment}},
  journal = {Phys. Rev. Lett.}, volume = {137}, pages = {091806}, year = {2026},
  doi     = {10.1103/jvqf-njpj},
  eprint  = {2512.08065}, archivePrefix = {arXiv}
}

@article{Kaplinghat:2013yxa,
  author  = {Kaplinghat, Manoj and Tulin, Sean and Yu, Hai-Bo},
  title   = {{Direct Detection Portals for Self-interacting Dark Matter}},
  journal = {Phys. Rev. D}, volume = {89}, pages = {035009}, year = {2014},
  eprint  = {1310.7945}, archivePrefix = {arXiv}
}

@article{Loeb:2010gj,
  author  = {Loeb, Abraham and Weiner, Neal},
  title   = {{Cores in Dwarf Galaxies from Dark Matter with a Yukawa Potential}},
  journal = {Phys. Rev. Lett.}, volume = {106}, pages = {171302}, year = {2011},
  eprint  = {1011.6374}, archivePrefix = {arXiv}
}

@article{Lewin:1995rx,
  author  = {Lewin, J. D. and Smith, P. F.},
  title   = {{Review of mathematics, numerical factors, and corrections for dark matter experiments based on elastic nuclear recoil}},
  journal = {Astropart. Phys.}, volume = {6}, pages = {87}, year = {1996}
}

@article{Baxter:2021pqo,
  author  = {Baxter, D. and others},
  title   = {{Recommended conventions for reporting results from direct dark matter searches}},
  journal = {Eur. Phys. J. C}, volume = {81}, pages = {907}, year = {2021},
  eprint  = {2105.00599}, archivePrefix = {arXiv}
}

@article{Cline:2013gha,
  author  = {Cline, James M. and Scott, Pat and Kainulainen, Kimmo and Weniger, Christoph},
  title   = {{Update on scalar singlet dark matter}},
  journal = {Phys. Rev. D}, volume = {88}, pages = {055025}, year = {2013},
  eprint  = {1306.4710}, archivePrefix = {arXiv}
}

@misc{Adhikari:2022sbh,
  author  = {Adhikari, Susmita and others},
  title   = {{Astrophysical Tests of Dark Matter Self-Interactions}},
  eprint  = {2207.10638},
  archivePrefix = {arXiv},
  year    = {2022}
}

@article{Carlson:1992fn,
  author  = {Carlson, Eric D. and Machacek, Marie E. and Hall, Lawrence J.},
  title   = {{Self-interacting dark matter}},
  journal = {Astrophys. J.}, volume = {398}, pages = {43}, year = {1992}
}

@article{Dutta:2024ydz,
  author  = {Dutta, Manoranjan and Mahapatra, Satyabrata},
  title   = {{Mini-review on self-interacting dark matter}},
  journal = {Eur. Phys. J. Spec. Top.}, volume = {233}, pages = {2113}, year = {2024},
  doi     = {10.1140/epjs/s11734-024-01121-6}
}

@article{Vogelsberger:2012ku,
  author  = {Vogelsberger, Mark and Zavala, Jesus and Loeb, Abraham},
  title   = {{Subhaloes in self-interacting galactic dark matter haloes}},
  journal = {Mon. Not. Roy. Astron. Soc.}, volume = {423}, pages = {3740}, year = {2012},
  doi     = {10.1111/j.1365-2966.2012.21182.x},
  eprint  = {1201.5892}, archivePrefix = {arXiv}
}

@article{Rocha:2012jg,
  author  = {Rocha, Miguel and Peter, Annika H. G. and Bullock, James S. and Kaplinghat, Manoj and Garrison-Kimmel, Shea and O{\~n}orbe, Jose and Moustakas, Leonidas A.},
  title   = {{Cosmological simulations with self-interacting dark matter {I}: constant density cores and substructure}},
  journal = {Mon. Not. Roy. Astron. Soc.}, volume = {430}, pages = {81}, year = {2013},
  doi     = {10.1093/mnras/sts514},
  eprint  = {1208.3025}, archivePrefix = {arXiv}
}

@article{Peter:2012jh,
  author  = {Peter, Annika H. G. and Rocha, Miguel and Bullock, James S. and Kaplinghat, Manoj},
  title   = {{Cosmological simulations with self-interacting dark matter {II}: halo shapes vs. observations}},
  journal = {Mon. Not. Roy. Astron. Soc.}, volume = {430}, pages = {105}, year = {2013},
  doi     = {10.1093/mnras/sts535},
  eprint  = {1208.3026}, archivePrefix = {arXiv}
}

@article{Oman:2015xda,
  author  = {Oman, Kyle A. and others},
  title   = {{The unexpected diversity of dwarf galaxy rotation curves}},
  journal = {Mon. Not. Roy. Astron. Soc.}, volume = {452}, pages = {3650}, year = {2015},
  doi     = {10.1093/mnras/stv1504},
  eprint  = {1504.01437}, archivePrefix = {arXiv}
}

@article{Kamada:2016euw,
  author  = {Kamada, Ayuki and Kaplinghat, Manoj and Pace, Andrew B. and Yu, Hai-Bo},
  title   = {{How the self-interacting dark matter model explains the diverse galactic rotation curves}},
  journal = {Phys. Rev. Lett.}, volume = {119}, pages = {111102}, year = {2017},
  doi     = {10.1103/PhysRevLett.119.111102},
  eprint  = {1611.02716}, archivePrefix = {arXiv}
}

@article{Feng:2009hw,
  author  = {Feng, Jonathan L. and Kaplinghat, Manoj and Yu, Hai-Bo},
  title   = {{Halo Shape and Relic Density Exclusions of Sommerfeld-Enhanced Dark Matter Explanations of Cosmic Ray Excesses}},
  journal = {Phys. Rev. Lett.}, volume = {104}, pages = {151301}, year = {2010},
  eprint  = {0911.0422}, archivePrefix = {arXiv}
}

@article{Buckley:2009in,
  author  = {Buckley, Matthew R. and Fox, Patrick J.},
  title   = {{Dark Matter Self-Interactions and Light Force Carriers}},
  journal = {Phys. Rev. D}, volume = {81}, pages = {083522}, year = {2010},
  eprint  = {0911.3898}, archivePrefix = {arXiv}
}

@article{Tulin:2012wi,
  author  = {Tulin, Sean and Yu, Hai-Bo and Zurek, Kathryn M.},
  title   = {{Resonant Dark Forces and Small Scale Structure}},
  journal = {Phys. Rev. Lett.}, volume = {110}, pages = {111301}, year = {2013},
  eprint  = {1210.0900}, archivePrefix = {arXiv}
}

@article{Gondolo:1990dk,
  author  = {Gondolo, Paolo and Gelmini, Graciela},
  title   = {{Cosmic abundances of stable particles: Improved analysis}},
  journal = {Nucl. Phys. B}, volume = {360}, pages = {145--179}, year = {1991}
}

@article{Iengo:2009ni,
  author  = {Iengo, Roberto},
  title   = {{Sommerfeld enhancement: General results from field theory diagrams}},
  journal = {JHEP}, volume = {2009}, number = {05}, pages = {024}, year = {2009},
  doi     = {10.1088/1126-6708/2009/05/024},
  eprint  = {0902.0688}, archivePrefix = {arXiv}
}

@article{Cassel:2009wt,
  author  = {Cassel, S.},
  title   = {{Sommerfeld factor for arbitrary partial wave processes}},
  journal = {J. Phys. G}, volume = {37}, pages = {105009}, year = {2010},
  eprint  = {0903.5307}, archivePrefix = {arXiv}
}

@article{Bernal:2015ova,
  author  = {Bernal, Nicol{\'a}s and Chu, Xiaoyong and Garcia-Cely, Camilo and Hambye, Thomas and Zaldivar, Bryan},
  title   = {{Production Regimes for Self-Interacting Dark Matter}},
  journal = {JCAP}, volume = {2016}, number = {03}, pages = {018}, year = {2016},
  doi     = {10.1088/1475-7516/2016/03/018},
  eprint  = {1510.08063}, archivePrefix = {arXiv}
}

@article{Zavala:2012us,
  author  = {Zavala, Jesus and Vogelsberger, Mark and Walker, Matthew G.},
  title   = {{Constraining Self-Interacting Dark Matter with the {Milky Way}'s dwarf spheroidals}},
  journal = {Mon. Not. Roy. Astron. Soc.}, volume = {431}, pages = {L20}, year = {2013},
  eprint  = {1211.6426}, archivePrefix = {arXiv}
}

@article{Escudero:2018mvt,
  author  = {Escudero, Miguel},
  title   = {{Neutrino decoupling beyond the Standard Model: CMB constraints on the Dark Matter mass with a fast and precise $N_{\rm eff}$ evaluation}},
  journal = {JCAP}, volume = {2019}, number = {02}, pages = {007}, year = {2019},
  eprint  = {1812.05605}, archivePrefix = {arXiv}
}

@article{Winkler:2018qyg,
  author  = {Winkler, Martin Wolfgang},
  title   = {{Decay and detection of a light scalar boson mixing with the Higgs boson}},
  journal = {Phys. Rev. D}, volume = {99}, pages = {015018}, year = {2019},
  eprint  = {1809.01876}, archivePrefix = {arXiv}
}

@article{Kouvaris:2014uoa,
  author  = {Kouvaris, Chris and Shoemaker, Ian M. and Tuominen, Kimmo},
  title   = {{Self-Interacting Dark Matter through the Higgs Portal}},
  journal = {Phys. Rev. D}, volume = {91}, pages = {043519}, year = {2015},
  doi     = {10.1103/PhysRevD.91.043519},
  eprint  = {1411.3730}, archivePrefix = {arXiv}
}

@article{Kainulainen:2015sva,
  author  = {Kainulainen, Kimmo and Tuominen, Kimmo and Vaskonen, Ville},
  title   = {{Self-interacting dark matter and cosmology of a light scalar mediator}},
  journal = {Phys. Rev. D}, volume = {93}, pages = {015016}, year = {2016},
  note    = {[Erratum: Phys. Rev. D 95, 079901 (2017)]},
  doi     = {10.1103/PhysRevD.93.015016},
  eprint  = {1507.04931}, archivePrefix = {arXiv}
}

@article{vandenAarssen:2012vpm,
  author  = {van den Aarssen, Laura G. and Bringmann, Torsten and Pfrommer, Christoph},
  title   = {{Is dark matter with long-range interactions a solution to all small-scale problems of {$\Lambda$CDM} cosmology?}},
  journal = {Phys. Rev. Lett.}, volume = {109}, pages = {231301}, year = {2012},
  doi     = {10.1103/PhysRevLett.109.231301},
  eprint  = {1205.5809}, archivePrefix = {arXiv}
}

@article{Hambye:2019tjt,
  author  = {Hambye, Thomas and Vanderheyden, Laurent},
  title   = {{Minimal self-interacting dark matter models with light mediator}},
  journal = {JCAP}, volume = {2020}, number = {05}, pages = {001}, year = {2020},
  doi     = {10.1088/1475-7516/2020/05/001},
  eprint  = {1912.11708}, archivePrefix = {arXiv}
}

@misc{Wang:2026cyl,
    author = "Wang, Luqi and Guo, Shu-Yuan and Liu, Xuewen and Zhu, Bin",
    title = "{Revisiting neutrino-assisted self-interacting dark matter}",
    eprint = "2610.06151",
    archivePrefix = "arXiv",
    month = "10",
    year = "2026"
}

@article{Borah:2024wos,
    author = "Borah, Debasish and Mahapatra, Satyabrata and Paul, Partha Kumar and Sahu, Narendra and Shukla, Prashant",
    title = "{Asymmetric self-interacting dark matter with a canonical seesaw model}",
    eprint = "2404.14912",
    archivePrefix = "arXiv",
    doi = "10.1103/PhysRevD.110.035033",
    journal = "Phys. Rev. D",
    volume = "110",
    number = "3",
    pages = "035033",
    year = "2024"
}

@article{Dutta:2025xlv,
    author = "Dutta, Manoranjan and Narendra, Nimmala",
    title = "{Common origin of asymmetric self-interacting dark matter and Dirac leptogenesis}",
    eprint = "2506.22388",
    archivePrefix = "arXiv",
    doi = "10.1103/6s66-twc5",
    journal = "Phys. Rev. D",
    volume = "112",
    number = "11",
    pages = "115043",
    year = "2025"
}

@article{Jia:2020epjc,
  author  = {Jia, Lian-Bao},
  title   = {{Velocity-dependent self-interacting dark matter from thermal freeze-out and tests in direct detections}},
  journal = {Eur. Phys. J. C}, volume = {80}, pages = {143}, year = {2020},
  doi     = {10.1140/epjc/s10052-020-7656-9},
  eprint  = {1910.05633}, archivePrefix = {arXiv}
}

@article{RomeroJorge:2026dmz,
  author  = {Romero Jorge, A. W. and Sagunski, L. and Yuan, Guan-Wen and Song, T. and Bratkovskaya, E.},
  title   = {{Combined constraints on dark photons from high-energy collisions, cosmology, and astrophysics}},
  journal = {Phys. Rev. D}, volume = {113}, pages = {055052}, year = {2026},
  doi     = {10.1103/dmzt-4wsz},
  eprint  = {2601.15066}, archivePrefix = {arXiv}
}

@article{Dutta:2021wbn,
  author  = {Dutta, Manoranjan and Mahapatra, Satyabrata and Borah, Debasish and Sahu, Narendra},
  title   = {{Self-interacting Inelastic Dark Matter in the light of {XENON1T} excess}},
  journal = {Phys. Rev. D}, volume = {103}, pages = {095018}, year = {2021},
  doi     = {10.1103/PhysRevD.103.095018}
}

@article{Borah:2021pet,
  author  = {Borah, Debasish and Dutta, Manoranjan and Mahapatra, Satyabrata and Sahu, Narendra},
  title   = {{Self-interacting dark matter via right handed neutrino portal}},
  journal = {Phys. Rev. D}, volume = {105}, pages = {015004}, year = {2022},
  doi     = {10.1103/PhysRevD.105.015004}
}

@article{Borah:2021rbx,
  author  = {Borah, Debasish and Dutta, Manoranjan and Mahapatra, Satyabrata and Sahu, Narendra},
  title   = {{Singlet-doublet self-interacting dark matter and radiative neutrino mass}},
  journal = {Phys. Rev. D}, volume = {105}, pages = {075019}, year = {2022},
  doi     = {10.1103/PhysRevD.105.075019},
  eprint  = {2112.06847}, archivePrefix = {arXiv}
}

@misc{Dutta:2023nsc,
  author  = {Dutta, Manoranjan},
  title   = {{Self-interacting dark matter in non-standard cosmology}},
  eprint  = {2310.03909}, archivePrefix = {arXiv},
  year    = {2023}
}

@article{Petraki:2014uza,
  author  = {Petraki, Kalliopi and Pearce, Lauren and Kusenko, Alexander},
  title   = {{Self-interacting asymmetric dark matter coupled to a light massive dark photon}},
  journal = {JCAP}, volume = {2014}, number = {07}, pages = {039}, year = {2014},
  doi     = {10.1088/1475-7516/2014/07/039},
  eprint  = {1403.1077}, archivePrefix = {arXiv}
}

@article{vonHarling:2014kha,
  author  = {von Harling, Benedict and Petraki, Kalliopi},
  title   = {{Bound-state formation for thermal relic dark matter and unitarity}},
  journal = {JCAP}, volume = {2014}, number = {12}, pages = {033}, year = {2014},
  doi     = {10.1088/1475-7516/2014/12/033},
  eprint  = {1407.7874}, archivePrefix = {arXiv}
}

@article{Kahlhoefer:2017umn,
  author  = {Kahlhoefer, Felix and Schmidt-Hoberg, Kai and Wild, Sebastian},
  title   = {{Dark matter self-interactions from a general spin-0 mediator}},
  journal = {JCAP}, volume = {2017}, number = {08}, pages = {003}, year = {2017},
  doi     = {10.1088/1475-7516/2017/08/003},
  eprint  = {1704.02149}, archivePrefix = {arXiv}
}

@article{Hufnagel:2017dgo,
  author  = {Hufnagel, Marco and Schmidt-Hoberg, Kai and Wild, Sebastian},
  title   = {{BBN constraints on MeV-scale dark sectors. Part I. Sterile decays}},
  journal = {JCAP}, volume = {2018}, number = {02}, pages = {044}, year = {2018},
  doi     = {10.1088/1475-7516/2018/02/044},
  eprint  = {1712.03972}, archivePrefix = {arXiv}
}

@article{DelNobile:2015uua,
  author  = {Del Nobile, Eugenio and Kaplinghat, Manoj and Yu, Hai-Bo},
  title   = {{Direct detection signatures of self-interacting dark matter with a light mediator}},
  journal = {JCAP}, volume = {2015}, number = {10}, pages = {055}, year = {2015},
  doi     = {10.1088/1475-7516/2015/10/055},
  eprint  = {1507.04007}, archivePrefix = {arXiv}
}

@article{Hunter:2007ouj,
  author  = {Hunter, J. D.},
  title   = {{Matplotlib: A 2D graphics environment}},
  journal = {Comput. Sci. Eng.}, volume = {9}, pages = {90}, year = {2007},
  doi     = {10.1109/MCSE.2007.55}
}

\end{document}